\documentclass[aip,pop,preprint,10pt,amsmath,amssymb,secnumarabic,article-title,tightenlines]{revtex4-2}
\usepackage[T1]{fontenc}
\usepackage{stix}
\usepackage[hidelinks]{hyperref}

\usepackage{amsthm,bm}
\usepackage{booktabs,array,longtable,graphicx,url,seqsplit,placeins}
\usepackage{xcolor,tikz}
\usetikzlibrary{arrows.meta,backgrounds,calc,fit,positioning,shapes.geometric}

\graphicspath{{figures/}}
\newcommand{\citeA}{\citet}
\newtheorem{proposition}{Proposition}

\newcommand{\eps}{\varepsilon}
\newcommand{\Dop}{\mathsf D}
\newcommand{\Pop}{\mathsf P}
\newcommand{\Rop}{\mathsf R}
\newcommand{\Lop}{\mathsf L}
\newcommand{\Gop}{\mathsf G}
\newcommand{\Hop}{\mathsf H}
\newcommand{\Wt}{\widetilde{\mathsf W}}
\newcommand{\Xii}{\Xi}

\newcommand{\dgX}{{\dagger_\Xi}}
\newcommand{\Poi}[2]{\{#1,#2\}}

\newcommand{\Xv}{\mathbf X_\perp}
\newcommand{\kv}{\boldsymbol\kappa}

\makeatletter
\providecommand{\equationalias}[1]{%
  \protected@write\@auxout{}{%
    \string\newlabel{#1}{{\theequation}{\thepage}{}{equation.\theHequation}{}}%
  }%
}
\makeatother

\begin{document}
\title{First-order Maxwell--Wigner transport of two-frequency coherence in cold magnetized plasmas}
\author{Tibor Durgonics}
\email{tibdu@space.dtu.dk}
\author{Sarah Schultz Beeck}
\affiliation{Department of Space Research and Space Technology, Technical University of Denmark,
Elektrovej, Building 327, 2800 Kongens Lyngby, Denmark}
\begin{abstract}
A radio receiver comparing two carriers measures a projection of the complex
electric field at each frequency. We derive a first-order Maxwell--Wigner
transport law for their coherence in a prescribed, smooth, cold,
collisionless magnetized plasma. Exact elimination of the longitudinal
fields retains the mixed contribution that requires both transverse directions.
A reduction of the positive-flux forward pair reconstructs the fields in
independently chosen polarization frames. When the forward propagation
constants coincide, the individual eigenvectors become ambiguous while the
reconstructed receiver output remains regular, provided the pair is
isolated from the excluded modes. We test the reconstructed fields and
their complex two-frequency voltage product against ordered Maxwell
propagation. For stratified finite-band packets at carrier ratio 1.6,
the relative receiver-error bound stays below 0.4\% at three field strengths.
At zero field the forward pair is degenerate along the entire path. In a plasma with transverse variation, we propagate 25 scalar Fourier modes over one reference wavelength. Both generators reproduce the two-carrier voltage product within 1\% of the finite Maxwell reference. The complete first-order generator reduces the error by a factor of 57 compared with the principal control. The residual bounds are 0.36\% for the complete model and 3.3\% for the control, so only the complete model certifies the 1\% tolerance. For a beam centered on a magnetic X-line, the ordinary polarization line has direction-dependent limits at the null, yet the forward-pair reconstruction bounds the voltage-product error at 0.52\%. The model connects coupled-mode dynamics to terrestrial and interplanetary radio receivers.
\end{abstract}
\maketitle

\hypersetup{pdftitle={First-order Maxwell--Wigner transport of two-frequency coherence in cold magnetized plasmas},
pdfauthor={Tibor Durgonics; Sarah Schultz Beeck},
pdfsubject={Deterministic two-frequency vector-wave propagation},
pdfkeywords={magnetized plasma waves, coupled-mode theory, two-frequency coherence, Maxwell--Wigner transport, polarization degeneracy, field reconstruction}}
\section{Introduction}\label{sec:intro}

Consider two phase-referenced radio waves crossing a prescribed magnetized
plasma. At each carrier an antenna projects the electric field onto a
specified response. Multiplying one voltage by the complex conjugate of the
other retains the relative phase and amplitudes. Predicting this product
becomes delicate when the two forward modes approach the same axial
propagation constant. At coincidence their individual polarization vectors
can be rotated within the forward subspace. The measured product must be
independent of that choice at each carrier. Its phase requires a common
time origin and a known relative phase reference between channels
(Section~\ref{sec:wigner}).

Dispersion, refraction, diffraction and mode coupling act together on the
vector field \cite{Budden1985,Stix1992}. We propagate the two forward modes
as a single subspace at each carrier and reconstruct the physical fields
before applying the antenna response. The construction stays regular at
internal coincidence while the pair remains separated from the excluded
modes and carries positive axial flux. This question arises for navigation
signals crossing Earth's ionosphere and for spacecraft radio links through
the solar wind and corona \cite{MoleraCalvesEtAl2014,StockerEtAl2018}.
The inputs are the local dielectric tensor and its spatial variation along the path.

The construction connects three established descriptions of vector waves.
Four-component
tangential-field systems give range-oriented Maxwell equations in anisotropic
media \cite{Berreman1972,Eidner1989}. Microlocal diagonalization and
pseudodifferential factorization give directional evolution operators in electromagnetic, scalar Helmholtz and acoustic settings
\cite{AntoineBarucq2001,FishmanMcCoy1984,deHoop1996}, while flux-normalized
one-way decompositions organize their energy and reciprocity properties
\cite{Wapenaar2020}. Vector geometrical optics and effective multicomponent
wave dynamics retain polarization transport and subleading corrections
\cite{Bliokh2007,LittlejohnFlynn1991,EmmrichWeinstein1996}.
Ruiz and Dodin treated coupled polarization dynamics \cite{RuizDodin2017}.
The quasioptical theory of \citeA{DodinEtAl2019I} evolves active modes and
reconstructs the contribution of the remaining modes to the field.
Companion papers apply the theory to electromagnetic beams in magnetized
plasma \cite{YanagiharaEtAl2019II,YanagiharaEtAl2019III}. For distinct
forward propagation constants, we give the first-order change of variables
between the electric and tangential-field descriptions. That comparison
uses the inverse separation of the two constants
(Section~\ref{sec:finite-magnetized-comparison}). Evolving the whole pair
allows the two-frequency construction to reach coincidence.

The phase-space constructions of Wigner and Moyal \cite{Wigner1932,Moyal1949} underlie matrix Wigner measures and transport descriptions of vector-wave coherence \cite{Gerard1997,Ryzhik1996}.
\citeA{Fannjiang2007a,Fannjiang2007b} derived polarized two-frequency
Maxwell--Wigner equations and random-medium transport; the extended
formulation also uses common-position arguments and develops deterministic
geometrical-optics transport. \citeA{AkianSavin2024} derive deterministic
modal transport with polarization connections before introducing stochastic
scattering, in a material setting that includes bianisotropy and dissipation.
The present construction combines this two-carrier description with an
explicit forward Maxwell reduction and physical field reconstruction.

Global Navigation Satellite System (GNSS) signals crossing the ionosphere
motivate the terrestrial application \cite{LudwigBarbosaEtAl2020}.
Ionospheric two-frequency coherence also has a substantial stochastic
literature, including mutual-coherence calculations
\cite{Knepp1983a,WagenYeh1989}, fluctuating-channel models
\cite{GhermZernovStrangeways2005}, and multifrequency scintillation
simulation \cite{RinoEtAl2018}. \citeA{BorceaGarnier2016} describe how
small permittivity fluctuations produce cumulative scattering of
polarized electromagnetic waves. Here the plasma realization and incident
field pair are prescribed. The resulting deterministic propagator supplies
a possible kernel for an ensemble model, whose averaging and closure would
constitute a further step.

The contribution is an explicit forward-field and receiver-observable realization of first-order
Maxwell--Wigner transport (MWT): an ordered axial-flux-normalized generator,
its physical field reconstruction, and computable two-carrier receiver-error
estimates. Exact longitudinal elimination preserves coefficient--derivative
ordering, including the mixed two-transverse term. The dynamic positive-flux
projector and normalized frames produce the complete six-term generator
in Eq.~\eqref{eq:g1-six-term}, while independently reduced carrier spaces
define the frame-covariant cross state. Weyl--Moyal and
isolated-cluster reduction \cite{PanatiSpohnTeufel,Teufel2003}, together with
positive-subspace geometry and Maxwell splitting
\cite{Gheondea1988,Jonsson2009}, supply the underlying mathematical tools.

Table~\ref{tab:assumptions-compact} summarizes the conditions for the reduction.
A nonseparable synthetic Hermitian dielectric tests the complete transverse
ordering and its mixed subprincipal block
(Eq.~\eqref{eq:2d-D1-mixed-matrix}). Electric-parent and reduced-generator
comparisons in Sections~\ref{sec:comparison-full-transverse-parent}--
\ref{sec:finite-magnetized-comparison} recover the shared Maxwell content of
\citeA{DodinEtAl2019I}, including passive reconstruction and an explicit
amplitude map. Separately, divergence-free stratified plasma backgrounds
supply an exact rotating-field reference and a finite-angle packet/receiver
error estimate (Sections~\ref{sec:global-frame-benchmark} and
\ref{sec:packet-receiver-test}). The varying-density example retains a
nonzero reconstruction correction at exact internal degeneracy (Table~\ref{tab:packet-receiver}).

The practical question is whether a reduced calculation can establish a
receiver-error tolerance before a separate Maxwell reference is propagated.
In the finite transverse example, both the complete and principal
generators give relative discrepancies below 1\% against the reference.
With the launch and reconstruction held fixed, only the complete
generator's residual bound establishes that tolerance
(Table~\ref{tab:transverse-receiver-decision}). The comparison covers one
reference wavelength in the specified finite Fourier model. Isolated-band effective Maxwell estimates, including internal
crossings, are established for modulated photonic crystals
\cite{DeNittisLein2014}. Here a fixed-frequency axial realization gives
computable residual constants and an unequal-frequency packet bound
(Section~\ref{sec:packet-receiver-bound}). For transverse inhomogeneity,
material stability estimates and the actual Weyl reconstruction give a
sufficient receiver-error bound against a specified Fourier-compressed
reference (Section~\ref{sec:transverse-receiver-certificate}), using the
evolution-residual and reduced-Maxwell output framework
\cite{JaweckiAuzingerKoch2020,ChenEtAl2010,HessBenner2016}. The same residual bound applies to a beam centered on a magnetic X-line, where an individual polarization line has no continuous extension (Section~\ref{sec:transverse-receiver-results}).

Our earlier GNSS framework develops
Jones--Stokes weak-screen diagnostics,
including Faraday-angle and frequency-normalized relations
\cite{DurgonicsBeeckUnified2026}. The present work derives the ordered
propagation operator, field reconstruction and error estimates required to
compute such vector outputs. A companion preprint treats the coherency-based
measurement construction \cite{DurgonicsBeeckCoherency2026}.

Sections~\ref{sec:maxwell}--\ref{sec:2d} derive the ordered system and its
forward generator; Section~\ref{sec:wigner} constructs two-frequency
transport. Section~\ref{sec:results} compares the reduced dynamics with the
ordered four-component Maxwell reference and tests their structural and
asymptotic properties. Sections~\ref{sec:discussion} and
\ref{sec:conclusions} discuss the interpretation and extensions.

\begin{figure*}[t]
  \centering
  \includegraphics[width=16.9cm]{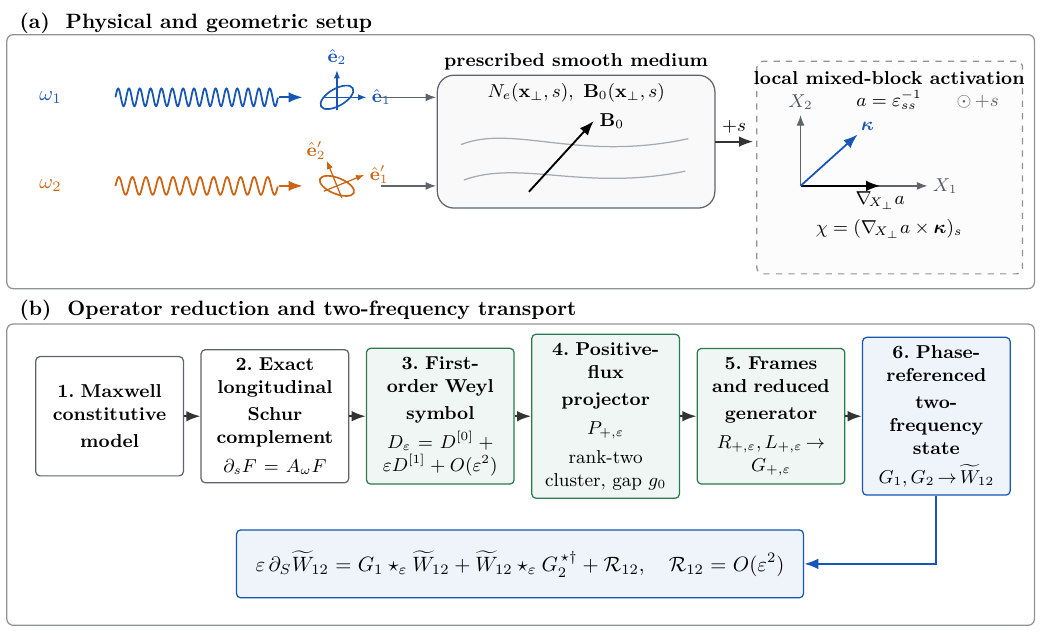}
  \caption{%
    Physical setup and reduction architecture. Panel (a) shows two
    phase-referenced carriers propagating through a prescribed magnetized ionosphere
    on a common transverse position--wavevector chart. In the inset,
    \(X_\perp\) and \(S\) are the normalized transverse and range coordinates,
    \(\boldsymbol{\kappa}\) is the normalized transverse wavevector, and
    \(\varepsilon_{ss}\) is the longitudinal entry of the relative-permittivity
    tensor. For carrier \(j\), \(a_j=\varepsilon_{ss}^{-1}\) and
    \(\chi_j=(\nabla_{X_\perp}a_j\times\boldsymbol{\kappa})_s\); the mixed term
    vanishes for collinear vectors and requires both retained transverse
    coordinates. Panel (b) summarizes the six stages: constitutive Maxwell model,
    exact longitudinal Schur complement, first-order Weyl symbol, rank-two
    positive-flux projector, flux-normalized frames and reduced generator, and
    deterministic two-frequency cross-Wigner transport. The two frequency-resolved
    frames are independent, whereas the phase-space chart and inter-frequency phase
    reference are common. Detailed definitions and equations are given in
    Sections~3--7 and Supplementary Material Texts~S2--S6.
  }
  \label{fig:framework}
\end{figure*}

Figure~\ref{fig:framework} summarizes the physical setup and the six-stage reduction from the ordered transverse-Maxwell system to the deterministic two-frequency transport law.

\section{Assumptions and Validity Domain}
\label{sec:assumptions}

The construction concerns a prescribed, smooth, local, cold, collisionless
magneto-ionic medium. Table~\ref{tab:assumptions-compact} collects its
conditions; Supplementary Material Text~S1 details the assumptions and their
implications for applicability.

The physical examples in Texts S12--S14 prescribe a magnetic field $\mathbf B$ satisfying $\nabla\cdot\mathbf B=0$. The synthetic transverse-texture tests in Section~\ref{sec:results} and Text S8 prescribe the Hermitian dielectric directly.

\begin{table}[htbp]
\caption{Conditions for the first-order forward reduction and two-frequency state.}
\label{tab:assumptions-compact}
\centering\small
\begin{tabular}{p{0.23\linewidth}p{0.70\linewidth}}
\toprule
Structure & Required conditions \\
\midrule
Constitutive model & Linear, time-harmonic local cold-electron dielectric;
vacuum permeability; prescribed plasma and magnetic fields; zero loss and
collisions; invertible longitudinal block away from resonances and cutoffs. \\
Scale separation & Smooth variation on the medium scale relative to the
carrier wavelength; bounded symbols and derivatives on the retained support;
first-order symbol, projector, frames, and generator. \\
Forward cluster & Externally isolated rank-two positive-axial-flux cluster,
with propagating support separated from grazing and evanescence.
Internal ordinary--extraordinary degeneracy is admissible. \\
Geometry & Local Cartesian range chart with one or two transverse
coordinates. Frequency-dependent ray-centered charts require a canonical pullback. \\
Two-frequency state & Common physical position--wavevector chart,
frequency-independent normalization, common time origin, and prescribed
inter-frequency phase reference. A prescribed field pair, or a finite weighted
sum of prescribed pairs, defines the deterministic cross-density. \\
\bottomrule
\end{tabular}
\end{table}

For the radio-frequency fields, let $\mathbf E$ and $\mathbf H$ denote
the electric and magnetic field amplitudes, $\mathbf D$ the electric
displacement, and $\mathbf B$ the wave magnetic flux density, distinct from
the prescribed magnetic background. Let $\epsilon_0$ and $\mu_0$ be the
vacuum permittivity and permeability, and $\boldsymbol\epsilon_r$ the
relative dielectric tensor. The material relations are
\(\mathbf D=\epsilon_0\boldsymbol\epsilon_r\mathbf E\) and
\(\mathbf B=\mu_0\mathbf H\). Finite dielectric contrast, accumulated phase,
diffraction, anisotropy, and coupling within the forward cluster are admissible
under the stated smooth one-way scaling. Loss requires a biorthogonal
construction and revised balance laws. Gap closure, reflection, and substantial
backscatter require a bidirectional treatment.

The symbol and reconstruction statements concern fixed-range microlocalized
fields under the retained-subspace conditions specified below. Supporting
Table~S6 reports the constitutive, asymptotic, spectral, positive-type,
conditioning, Sylvester-residual, and occupied-spectrum diagnostics for the
original numerical cases. Their interpretation and numerical error floors
are given with the results in Section~\ref{sec:results}.

For those cases, ``registered'' refers to configurations and decision rules
fixed before the independent outputs were evaluated; the associated source
and configuration state is content-addressed. The supplementary convergence
benchmark is a development calculation with separately recorded
configuration and results.

\section{The Ordered Transverse--Maxwell System}
\label{sec:maxwell}

We now derive the exact ordered four-component range operator, its principal Weyl
symbol, and the one-transverse first-order ordered-to-Weyl correction. Supporting
Information Text S2 gives the component curl algebra, detailed Schur-complement
substitution, ordered-to-Weyl derivation, flux derivation, and full Appleton--Hartree
determinant reduction. The complete two-transverse first-order coefficient is derived in
Section~\ref{sec:2d}. Supplementary Material Text~S9 collects the recurring
analytical and numerical notation.

\subsection{Frequency-Domain Maxwell and Constitutive Conventions}
\label{sec:maxwell-conventions}

Use complex amplitudes at angular frequency $\omega$ and time $t$, with
$i^2=-1$, $\Re$ denoting the real part, and $\mathbf x$ denoting physical
position. Superscripts $\mathsf T$, $\dagger$ and $*$ denote transpose,
conjugate transpose (the Hilbert-space adjoint for operators), and scalar
complex conjugation, respectively; $I_n$ is the $n\times n$ identity matrix.
The relative dielectric tensor is specified below; the phasor convention is
\begin{equation}
\mathbf E_{\rm phys}(\mathbf x,t)=\Re\!\left[\mathbf E(\mathbf x;\omega)e^{-i\omega t}\right],
\qquad
\mathbf H_{\rm phys}(\mathbf x,t)=\Re\!\left[\mathbf H(\mathbf x;\omega)e^{-i\omega t}\right],
\label{eq:maxwell-time}
\end{equation}
Equation~\eqref{eq:maxwell-time} fixes the time-harmonic sign convention used throughout.
For nonzero \(\omega\),
\begin{equation}
\nabla\times\mathbf E=i\omega\mu_0\mathbf H,
\qquad
\nabla\times\mathbf H=-i\omega\epsilon_0\boldsymbol\epsilon_r\mathbf E.
\label{eq:maxwell-curl}
\end{equation}
The divergence constraints follow from these curl equations. Write \(s\) for the range coordinate and
\(\mathbf x_\perp\) for physical transverse position, so
\(\mathbf x=(\mathbf x_\perp,s)\). In the local plane-wave factor
\(\exp[i(\mathbf k_\perp\!\cdot\!\mathbf x_\perp+\beta s)]\),
\(\mathbf k_\perp\) is the transverse wavevector and \(\beta\) is the axial
wavenumber. Physical forwardness is assigned by positive axial flux rather than by the
sign of \(\beta\) alone.

Let \(\mathbf B_0=B_\parallel\mathbf b_3\), where
\(\{\mathbf b_1,\mathbf b_2,\mathbf b_3\}\) is an oriented orthonormal magnetic-field
frame and \(Q=[\mathbf b_1\ \mathbf b_2\ \mathbf b_3]\in SO(3)\), where \(SO(3)\) is the three-dimensional special orthogonal group. Define
\begin{equation}
\omega_{pe}^2={N_e e^2/\bigl(\epsilon_0m_e\bigr)},\qquad
X={\omega_{pe}^2/\omega^2},\qquad
\Omega_e=-{eB_\parallel/m_e},\qquad
Y={\Omega_e/\omega}.
\label{eq:cold-parameters}
\end{equation}
Here $N_e$ is electron number density, $e>0$ is the elementary-charge magnitude, $m_e$ is the electron mass, $\omega_{pe}$ is the electron plasma angular frequency, $\Omega_e$ is the signed electron gyrofrequency, and $X$ and $Y$ are the corresponding dimensionless cold-plasma parameters. The frequency magnitudes follow the NRL Plasma Formulary \cite{Beresnyak2023}.
The signed \(Y\) and the off-diagonal signs in
\begin{equation}
\boldsymbol\epsilon_B=
\begin{pmatrix}
S_{\rm St}&-iD_{\rm St}&0\\
iD_{\rm St}&S_{\rm St}&0\\
0&0&P_{\rm St}
\end{pmatrix},
\quad
P_{\rm St}=1-X,
\quad
S_{\rm St}=1-{X/\bigl(1-Y^2\bigr)},
\quad
D_{\rm St}={XY/\bigl(1-Y^2\bigr)}
\label{eq:stix-tensor}
\end{equation}
fix the handedness convention in Equation~\eqref{eq:stix-tensor}. The Cartesian dielectric tensor is
\begin{equation}
\boldsymbol\epsilon_r(\mathbf x_\perp,s;\omega)=Q\boldsymbol\epsilon_BQ^{\mathsf T}.
\label{eq:cartesian-dielectric}
\end{equation}
Equation~\eqref{eq:cartesian-dielectric} fixes the Cartesian rotation of the constitutive tensor. It is independent of the arbitrary rotation of \(\mathbf b_1,\mathbf b_2\) about
\(\mathbf b_3\), and is Hermitian away from the excluded collisionless resonances.

\subsection{Exact Longitudinal Elimination}
\label{sec:maxwell-elimination}

Decompose
\begin{equation}
\mathbf E=\binom{\mathbf E_\perp}{E_s},\qquad
\mathbf H=\binom{\mathbf H_\perp}{H_s},\qquad
\boldsymbol\epsilon_r=
\begin{pmatrix}
\boldsymbol\epsilon_{\perp\perp}&\boldsymbol\epsilon_{\perp s}\\
\boldsymbol\epsilon_{s\perp}&\epsilon_{ss}
\end{pmatrix},
\qquad
J=\begin{pmatrix}0&-1\\1&0\end{pmatrix},\qquad J^{-1}=-J.
\label{eq:block-decomposition}
\equationalias{eq:maxwell-transverse-rotation}
\equationalias{eq:transverse-J}
\end{equation}
Here ``longitudinal'' denotes the component along the range coordinate \(s\). Because the \(s\)-components of the curl
equations contain no range derivatives, \(E_s\) and \(H_s\) are constraint variables
reconstructed exactly from the transverse fields and their transverse derivatives.
Equations~\eqref{eq:transverse-curl}--\eqref{eq:longitudinal-system} separate the transverse evolution equations from the longitudinal algebraic subsystem:
\begin{align}
\partial_s\mathbf E_\perp
&=\nabla_\perp E_s-i\omega\mu_0J\mathbf H_\perp,
&
\partial_s\mathbf H_\perp
&=\nabla_\perp H_s+i\omega\epsilon_0J
(\boldsymbol\epsilon_{\perp\perp}\mathbf E_\perp+
\boldsymbol\epsilon_{\perp s}E_s),
\label{eq:transverse-curl}\\
i\omega\epsilon_0\epsilon_{ss}E_s
&=\nabla_\perp^{\mathsf T}J\mathbf H_\perp
-i\omega\epsilon_0\boldsymbol\epsilon_{s\perp}\mathbf E_\perp,
&
i\omega\mu_0H_s
&=-\nabla_\perp^{\mathsf T}J\mathbf E_\perp.
\label{eq:longitudinal-system}
\end{align}
On an open retained region where the positive constant \(c_\parallel\) supplies a lower bound,
\begin{equation}
|\epsilon_{ss}(\mathbf x_\perp,s;\omega)|\ge c_\parallel>0,
\label{eq:longitudinal-bound}
\end{equation}
the longitudinal block is locally invertible. With \(a=\epsilon_{ss}^{-1}\),
\begin{equation}
E_s=-a\boldsymbol\epsilon_{s\perp}\mathbf E_\perp
-{\bigl(i/\bigl(\omega\epsilon_0\bigr)\bigr)}a\nabla_\perp^{\mathsf T}J\mathbf H_\perp,
\qquad
H_s={\bigl(i/\bigl(\omega\mu_0\bigr)\bigr)}\nabla_\perp^{\mathsf T}J\mathbf E_\perp.
\label{eq:longitudinal-solution}
\end{equation}
Equation~\eqref{eq:longitudinal-solution} is the exact longitudinal reconstruction used in the Schur complement. The elimination preserves the order of each spatially varying coefficient and transverse derivative. Text S2.1--S2.2 gives the expanded substitution.

\subsection{Exact Ordered Four-Component Range Operator}
\label{sec:maxwell-ordered-operator}

For
\(F=(E_x,E_y,H_x,H_y)^{\mathsf T}\), the exact physical range equation is
\begin{equation}
\partial_sF=\mathcal A_\omega F,
\qquad
\mathcal A_\omega=
\begin{pmatrix}
\mathcal A_{EE}&\mathcal A_{EH}\\
\mathcal A_{HE}&\mathcal A_{HH}
\end{pmatrix},
\label{eq:ordered-range}
\end{equation}
with the inherited product ordering retained explicitly:
\begin{align}
\mathcal A_{EE}
&=-\nabla_\perp\circ(a\boldsymbol\epsilon_{s\perp}\,\cdot),
&
\mathcal A_{EH}
&=-i\omega\mu_0J-{\bigl(i/\bigl(\omega\epsilon_0\bigr)\bigr)}
\nabla_\perp\circ a\circ\nabla_\perp^{\mathsf T}J,
\label{eq:ordered-blocks-a}
\equationalias{eq:ordered-block-EE}
\equationalias{eq:ordered-block-EH}\\
\mathcal A_{HE}
&=i\omega\epsilon_0J
(\boldsymbol\epsilon_{\perp\perp}
-\boldsymbol\epsilon_{\perp s}a\boldsymbol\epsilon_{s\perp})
+{\bigl(i/\bigl(\omega\mu_0\bigr)\bigr)}\nabla_\perp\nabla_\perp^{\mathsf T}J,
&
\mathcal A_{HH}
&=J\boldsymbol\epsilon_{\perp s}a\nabla_\perp^{\mathsf T}J.
\label{eq:ordered-blocks-b}
\equationalias{eq:ordered-block-HE}
\equationalias{eq:ordered-block-HH}
\end{align}
The composition signs are essential: for example,
\(-\nabla_\perp(a\boldsymbol\epsilon_{s\perp}\mathbf E_\perp)\) contains both
coefficient- and field-gradient terms.

The local axial Poynting-flux density is
\begin{equation}
S_s
=
{\bigl(1/2\bigr)}\Re\!\left(E_xH_y^*-E_yH_x^*\right)
=
{\bigl(1/4\bigr)}F^\dagger\Xi F,
\qquad
\Xi=
\begin{pmatrix}
0&0&0&1\\
0&0&-1&0\\
0&-1&0&0\\
1&0&0&0
\end{pmatrix}.
\label{eq:flux-metric}
\equationalias{eq:maxwell-flux-metric}
\equationalias{eq:maxwell-integrated-flux}
\equationalias{eq:axial_flux_metric}
\end{equation}
For the collisionless Hermitian tensor and decaying or periodic transverse boundary
conditions, Poynting balance gives
\begin{equation}
\mathcal A_\omega^\dagger\Xi+\Xi\mathcal A_\omega=0,
\qquad
{\bigl(d/ds\bigr)}\int S_s\,d\mathbf x_\perp=0.
\label{eq:ordered-flux}
\equationalias{eq:ordered-flux-skew-adjoint}
\equationalias{eq:flux_operator_identity}
\end{equation}
Here \(\dagger\) includes the transverse \(L^2\)-operator adjoint; the first
identity is not merely a pointwise matrix relation.
For frozen coefficients, write the physical principal symbol as
\begin{equation}
D^{[0]}_{\rm phys}=iH^{[0]}_{\rm phys},
\qquad
H^{[0]}_{\rm phys}r=\beta r,
\label{eq:principal-phase}
\end{equation}
which fixes the axial phase convention used below.

\subsection{Normalized Weyl Symbol Through First Order}
\label{sec:maxwell-weyl}

Let $L_{\rm med}$ denote the common characteristic medium-variation scale and $k_*$ the common reference wavenumber used for all carrier frequencies. The Weyl scale-separation parameter is $\varepsilon=(k_*L_{\rm med})^{-1}$. Use the common frequency-independent scaling
\begin{equation}
\mathbf X_\perp={\mathbf x_\perp/L_{\rm med}},
\qquad
S={s/L_{\rm med}},
\qquad
\boldsymbol\kappa={\mathbf k_\perp/k_*},
\qquad
\varepsilon=(k_*L_{\rm med})^{-1}.
\label{eq:normalized-variables}
\equationalias{eq:maxwell-normalized-coordinates}
\equationalias{eq:common_scaling}
\end{equation}
With the standard semiclassical Weyl convention (Zworski, 2012),
\begin{equation}
\varepsilon\partial_SF
=\operatorname{Op}^{\rm W}_{\varepsilon}(D_\varepsilon)F,
\qquad
D_\varepsilon=D^{[0]}+\varepsilon D^{[1]}+O(\varepsilon^2),
\qquad
D_{\rm phys}=k_*D_\varepsilon.
\label{eq:normalized-range}
\equationalias{eq:maxwell-normalized-evolution}
\equationalias{eq:normalized_maxwell}
\equationalias{eq:maxwell-first-order-conversion}
\end{equation}
The ordered differential operator in Equation~\eqref{eq:ordered-range} is exact,
whereas \(D_\varepsilon\) in Equation~\eqref{eq:normalized-range} is its local
Weyl expansion through the retained order. The physical first-order correction is
\(\delta D^{[1]}_{\rm phys}=k_*\varepsilon D^{[1]}\); it already contains the
first-order smallness and is not multiplied by a second factor of \(\varepsilon\).

Writing \(D^{[0]}=iH^{[0]}\), the principal blocks are
\begin{align}
H^{[0]}_{EE}
&=-\boldsymbol\kappa a\boldsymbol\epsilon_{s\perp},
&
H^{[0]}_{EH}
&=-{\bigl(\omega\mu_0/k_*\bigr)}J
+{\bigl(k_*/\bigl(\omega\epsilon_0\bigr)\bigr)}
\boldsymbol\kappa a\boldsymbol\kappa^{\mathsf T}J,
\label{eq:principal-blocks-a}\\
H^{[0]}_{HE}
&={\bigl(\omega\epsilon_0/k_*\bigr)}J
(\boldsymbol\epsilon_{\perp\perp}
-\boldsymbol\epsilon_{\perp s}a\boldsymbol\epsilon_{s\perp})
-{\bigl(k_*/\bigl(\omega\mu_0\bigr)\bigr)}
\boldsymbol\kappa\boldsymbol\kappa^{\mathsf T}J,
&
H^{[0]}_{HH}
&=J\boldsymbol\epsilon_{\perp s}a\boldsymbol\kappa^{\mathsf T}J.
\label{eq:principal-blocks-b}
\end{align}
Let \(d\in\{1,2\}\) denote the number of retained transverse coordinates.
For the left Kohn--Nirenberg convention,
\begin{equation}
\sigma_{\rm W}=\sigma_{\rm KN}
+{\bigl(i\varepsilon/2\bigr)}
\sum_{\alpha=1}^{d}
\partial_{X_\alpha}\partial_{\kappa_\alpha}\sigma_{\rm KN}
+O(\varepsilon^2).
\label{eq:kn-to-weyl}
\end{equation}
The complete component derivation is in Supplementary Material Text S2.3. For one retained coordinate,
\begin{equation}
D^{[1]}_{\rm 1D}={\bigl(1/2\bigr)}
\begin{pmatrix}
-\partial_{X_1}(a\epsilon_{sx})&-\partial_{X_1}(a\epsilon_{sy})&0&0\\
0&0&0&0\\
0&0&0&-\partial_{X_1}(a\epsilon_{ys})\\
0&0&0&+\partial_{X_1}(a\epsilon_{xs})
\end{pmatrix}.
\label{eq:D1-1D}
\equationalias{eq:maxwell-D1-one-transverse}
\equationalias{eq:one_d_subprincipal}
\end{equation}
For a collisionless Hermitian dielectric,
\begin{equation}
(D^{[1]}_{\rm 1D})^\dagger\Xi+\Xi D^{[1]}_{\rm 1D}=0.
\label{eq:D1-flux}
\end{equation}
Same-axis symmetric sandwiches have no first-order Weyl term; mixed-axis sandwiches
can produce the momentum-dependent sector derived in Section~\ref{sec:2d}.

\subsection{Principal Dispersion and Appleton--Hartree Check}
\label{sec:maxwell-appleton}

For a locally homogeneous plane wave,
\begin{equation}
F=r\,\exp\!\left[i(\mathbf k_\perp\cdot\mathbf x_\perp+\beta s)\right],
\qquad
H^{[0]}_{\rm phys}r=\beta r,
\qquad
\det(\beta I_4-H^{[0]}_{\rm phys})=0.
\label{eq:transverse-eigenproblem}
\end{equation}
Let $c$ denote the speed of light in vacuum. The longitudinal and magnetic eliminations are nonsingular on the retained domain, so
the transverse characteristic equation and
\begin{equation}
\det\!\left(n^2I_3-\mathbf n\mathbf n^{\mathsf T}
-\boldsymbol\epsilon_r\right)=0,
\qquad
\mathbf n={c(\mathbf k_\perp,\beta)/\omega},
\label{eq:electric-determinant}
\end{equation}
have the same admissible \(\beta\) roots. Their explicit reduction in Supplementary Material Text S2.5 gives
\begin{equation}
n_\pm^2
=1-{X/\left[1-{Y^2\sin^2\theta/\bigl(2(1-X)\bigr)}
\pm\sqrt{{Y^4\sin^4\theta/\bigl(4(1-X)^2\bigr)}+Y^2\cos^2\theta}\right]},
\label{eq:appleton-hartree}
\end{equation}
where $\theta$ is the angle between the wavevector and the magnetic-field
axis. This is the collisionless Appleton--Hartree relation \cite{Budden1985,Stix1992}. Exact
recovery checks the constitutive convention, longitudinal elimination, and principal
dispersion structure.

\subsection{Retained Phase-Space Region}
\label{sec:maxwell-retained}

Let $\mathcal X_\perp$ and $\mathcal K_\perp$ be the retained transverse
position and normalized-wavevector regions, and $I_S$ and $I_\omega$ the
normalized-range and angular-frequency intervals. Let $U_{\rm ret}$ be an
open neighborhood of the retained region; $C_b^\infty$ denotes smooth
functions with bounded derivatives. The subsequent construction is local on
\begin{equation}
\Omega_{\rm ret}\subset
\mathcal X_\perp\times\mathcal K_\perp\times I_S\times I_\omega,
\qquad
\inf_{\omega\in I_\omega}|\omega|\ge\omega_{\min}>0,
\qquad
D^{[0]},D^{[1]}\in C_b^\infty(U_{\rm ret};\mathbb C^{4\times4}).
\label{eq:retained-region}
\equationalias{eq:maxwell-retained-phase-space}
\equationalias{eq:maxwell-symbol-regularity}
\equationalias{eq:retained_region}
\end{equation}
The longitudinal bound holds uniformly on an open neighborhood \(U_{\rm ret}\), and
the retained phase-space support stays on real axial-wavenumber branches away from
constitutive singularities, resonances, reflection cutoffs, zero-flux grazing states, and
evanescent continuation. The first-order formulas involve only finitely many derivatives;
the operator-level remainder statements use the bounded symbol-class hypothesis stated
in Section~\ref{sec:projector}. The detailed retained-region conditions are specified in Supplementary Material Text S2.6.

\section{Superadiabatic Projector and Star-Biorthogonal Frames}
\label{sec:projector}

Section~\ref{sec:maxwell} produced
\(\Dop_\eps=\Dop^{[0]}+\eps\Dop^{[1]}+O(\eps^2)\) on the retained region
defined by Equation~\eqref{eq:maxwell-retained-phase-space}. We now isolate an
externally separated rank-two positive-flux cluster, construct its dynamic
first-order projector, and introduce flux-normalized frames. The construction
holds for \(d\in\{1,2\}\), with the explicit two-transverse
\(\Dop^{[1]}\) supplied in Section~\ref{sec:2d}. The full block algebra, Sylvester compatibility proof, frame-gauge construction, and
operator-level consistency check are given in Supplementary Material Text S3. The construction follows isolated-band
space-adiabatic perturbation theory, adapted here to the positive-flux Maxwell
metric and explicit range dependence
\cite{PanatiSpohnTeufel,Teufel2003,DeNittisLein2014}.

\subsection{Flux Structure and Isolated Positive-Type Cluster}
\label{sec:projector-flux-structure}
\label{sec:projector-cluster}

Define
\begin{equation}
\Hop_\eps:=-i\Dop_\eps
=
\Hop^{[0]}+\eps\Hop^{[1]}+O(\eps^2),
\qquad
\Hop^{[1]}=-i\Dop^{[1]}.
\label{eq:projector-H-expansion}
\end{equation}
For a square full-space symbol or operator \(A\), define the flux adjoint by
\begin{equation}
A^{\dgX}:=\Xii^{-1}A^\dagger\Xii ,
\label{eq:projector-flux-adjoint}
\end{equation}
with recurring notation collected in Supplementary Material Text S9. The
collisionless identity \eqref{eq:ordered-flux-skew-adjoint} and
\(\Dop^{[0]}=i\Hop^{[0]}\) imply
\begin{equation}
\left(\Hop^{[0]}\right)^{\dgX}=\Hop^{[0]},
\qquad
\left(\Hop^{[1]}\right)^{\dgX}=\Hop^{[1]},
\qquad
(A\star_\eps B)^{\dgX}
=
B^{\dgX}\star_\eps A^{\dgX}.
\label{eq:projector-H-flux-selfadjoint}
\equationalias{eq:projector-star-flux-adjoint}
\end{equation}
The explicit two-transverse first-order identity is verified in
Section~\ref{sec:2d}.

Through first order,
\begin{equation}
A\star_\eps B
=
AB+{\bigl(i\eps/2\bigr)}\Poi{A}{B}+O(\eps^2),
\qquad
\Poi{A}{B}
=
\sum_{\alpha=1}^{d}
\left(
\partial_{X_\alpha}A\,\partial_{\kappa_\alpha}B
-
\partial_{\kappa_\alpha}A\,\partial_{X_\alpha}B
\right).
\label{eq:projector-star-product}
\end{equation}
The bounded symbol class, cutoffs, and fixed-range operator interpretation are
given in Text S3.1.

For each \(z=(\Xv,\kv,S;\omega)\in\Omega_{\mathrm{ret}}\), let
\(\sigma_+(\Hop^{[0]}(z))\) denote an unordered real spectral cluster of
total algebraic multiplicity two, and let \(\mathcal V_+(z)\) denote its
associated spectral subspace. Require
the uniform external gap
\begin{equation}
\inf_{z\in\Omega_{\mathrm{ret}}}
\operatorname{dist}\!\left(
\sigma_+(\Hop^{[0]}(z)),
\operatorname{spec}\Hop^{[0]}(z)\setminus\sigma_+(\Hop^{[0]}(z))
\right)
\ge g_0>0
\label{eq:projector-external-gap}
\end{equation}
and uniform positive flux type
\begin{equation}
r^\dagger\Xii r
\ge c_+\lVert r\rVert^2,
\qquad
r\in\mathcal V_+(z),
\quad
z\in\Omega_{\mathrm{ret}},
\quad
c_+>0.
\label{eq:projector-positive-type}
\end{equation}
Internal ordinary/extraordinary approach or degeneracy is allowed; only separation
of the complete rank-two cluster from the excluded spectrum is required. The
positive-type condition is independent of the spectral gap and excludes flux-null
vectors from the retained cluster. For this four-field metric, rank two is
maximal positive. The complementary spectral space is consequently negative
definite and the complete principal spectrum is real;
Section~\ref{sec:global-positive-frame} gives the explicit construction and
conditioning bounds.

\subsection{Principal and Dynamic Projectors}
\label{sec:projector-riesz}
\label{sec:projector-superadiabatic}
\label{sec:projector-sylvester}

On a local neighborhood of \(z_0\), choose a positively oriented, conjugation-symmetric contour
\(\Gamma_{+,z_0}\) enclosing only the retained cluster and define
\begin{equation}
\Pop_+^{[0]}(z)
=
{\bigl(1/\bigl(2\pi i\bigr)\bigr)}
\oint_{\Gamma_{+,z_0}}
(\zeta I_4-\Hop^{[0]}(z))^{-1}\,d\zeta .
\label{eq:projector-riesz}
\end{equation}
The local definitions agree on overlaps and determine a smooth global rank-two
projector even where individual mode eigenvectors are not smooth. It satisfies
\begin{equation}
(\Pop_+^{[0]})^2=\Pop_+^{[0]},
\qquad
[\Hop^{[0]},\Pop_+^{[0]}]=0,
\qquad
\operatorname{rank}\Pop_+^{[0]}=2,
\qquad
(\Pop_+^{[0]})^{\dgX}=\Pop_+^{[0]},
\qquad
\mathsf Q_+^{[0]}:=I_4-\Pop_+^{[0]}.
\label{eq:projector-principal-identities}
\equationalias{eq:projector-principal-flux-selfadjoint}
\equationalias{eq:projector-complement}
\end{equation}
Thus \(\operatorname{Ran}\Pop_+^{[0]}(z)=\mathcal V_+(z)\).

Seek
\begin{equation}
\Pop_{+,\eps}
=
\Pop_+^{[0]}+\eps\Pop_+^{[1]}+O(\eps^2)
\label{eq:projector-expansion}
\end{equation}
subject to
\begin{equation}
\begin{aligned}
\Pop_{+,\eps}\star_\eps\Pop_{+,\eps}
&=\Pop_{+,\eps}+O(\eps^2),
\\
[\Dop_\eps,\Pop_{+,\eps}]_{\star_\eps}
-\eps\partial_S\Pop_{+,\eps}
&=O(\eps^2),
\\
\Pop_{+,\eps}^{\dgX}
&=\Pop_{+,\eps}+O(\eps^2).
\end{aligned}
\label{eq:projector-star-idempotence}
\equationalias{eq:projector-dynamic-invariance}
\equationalias{eq:projector-flux-selfadjoint}
\end{equation}
The explicit range derivative is required whenever the retained subspace varies
with \(S\).

Let \(P=\Pop_+^{[0]}\), \(Q=\mathsf Q_+^{[0]}\), and define
\begin{equation}
\mathsf B^{[1]}
=
-i\partial_SP
-{i/2}
\left(
\Poi{\Hop^{[0]}}{P}-\Poi{P}{\Hop^{[0]}}
\right)
+i[\Dop^{[1]},P].
\label{eq:projector-offdiagonal-driver}
\end{equation}
Star idempotence fixes
\[
PP_+^{[1]}P=-{\bigl(i/2\bigr)}P\{P,P\}P,
\qquad
QP_+^{[1]}Q=+{\bigl(i/2\bigr)}Q\{P,P\}Q.
\]
With
\[
\Hop_P^{[0]}=P\Hop^{[0]}P,
\qquad
\Hop_Q^{[0]}=Q\Hop^{[0]}Q,
\qquad
\mathcal S_z(X)=\Hop_Q^{[0]}(z)X-X\Hop_P^{[0]}(z),
\]
the external gap makes \(\mathcal S_z\) invertible pointwise, and the compact
first-order solution is
\begin{equation}
\begin{aligned}
X_{QP}
&:=
QP_+^{[1]}P
=
\mathcal S_z^{-1}(Q\mathsf B^{[1]}P),
\\
PP_+^{[1]}Q
&=
X_{QP}^{\dgX},
\\
P_+^{[1]}
&=
PP_+^{[1]}P
+
QP_+^{[1]}Q
+
X_{QP}
+
X_{QP}^{\dgX}.
\end{aligned}
\label{eq:projector-sylvester-map}
\equationalias{eq:projector-P1-QP}
\equationalias{eq:projector-P1-PQ}
\equationalias{eq:projector-P1-compact}
\end{equation}
No universal Euclidean bound
\(\|\mathcal S_z^{-1}\|\le g_0^{-1}\) is inferred from the eigenvalue gap alone.
Text S3.2--S3.3 gives the diagonal compatibility identities and the
flux-adjoint proof of the reverse block.

\subsection{Flux-Normalized Star-Biorthogonal Frames}
\label{sec:projector-frames}
\label{sec:projector-frame-gauge}

Choose a smooth principal frame satisfying
\begin{equation}
\Pop_+^{[0]}\Rop_+^{[0]}=\Rop_+^{[0]},
\qquad
\Rop_+^{[0]\dagger}\Xii\Rop_+^{[0]}=I_2,
\qquad
\Lop_+^{[0]}
:=
\Rop_+^{[0]\sharp}
=
\Rop_+^{[0]\dagger}\Xii,
\qquad
\Rop_+^{[0]}\Lop_+^{[0]}=\Pop_+^{[0]}.
\label{eq:projector-principal-frame-normalization}
\equationalias{eq:projector-principal-left-frame}
\end{equation}
Under the present maximal-positive four-field hypotheses, a global smooth
principal frame exists. Section~\ref{sec:global-positive-frame} constructs it;
the following equations also hold in any smooth local gauge.

Seek
\[
\Rop_{+,\eps}
=
\Rop_+^{[0]}+\eps\Rop_+^{[1]}+O(\eps^2),
\qquad
\Lop_{+,\eps}
=
\Lop_+^{[0]}+\eps\Lop_+^{[1]}+O(\eps^2),
\]
such that
\begin{equation}
\begin{aligned}
\Pop_{+,\eps}\star_\eps\Rop_{+,\eps}
&=\Rop_{+,\eps}+O(\eps^2),
&
\Lop_{+,\eps}\star_\eps\Pop_{+,\eps}
&=\Lop_{+,\eps}+O(\eps^2),
\\
\Lop_{+,\eps}\star_\eps\Rop_{+,\eps}
&=I_2+O(\eps^2),
&
\Rop_{+,\eps}\star_\eps\Lop_{+,\eps}
&=\Pop_{+,\eps}+O(\eps^2).
\end{aligned}
\label{eq:projector-frame-expansions}
\equationalias{eq:projector-frame-right-range}
\equationalias{eq:projector-frame-left-range}
\equationalias{eq:projector-frame-biorthogonality}
\equationalias{eq:projector-frame-resolution}
\end{equation}
Flux normalization is
\begin{equation}
\Rop_{+,\eps}^{\dagger}
\star_\eps\Xii\star_\eps\Rop_{+,\eps}
=
I_2+O(\eps^2),
\qquad
\Lop_{+,\eps}
=
\Rop_{+,\eps}^{\sharp}+O(\eps^2).
\label{eq:projector-frame-flux-normalization}
\end{equation}
The off-diagonal embedding corrections, general local gauge parameterization,
and balanced choice are given in Text S3.4.

Frames describing the same projector are related by a smooth star-invertible
reduced symbol \(\mathsf V_\eps\in\mathbb C^{2\times2}\):
\begin{equation}
\Rop_{+,\eps}'
=
\Rop_{+,\eps}\star_\eps\mathsf V_\eps,
\qquad
\Lop_{+,\eps}'
=
\mathsf V_{\eps,\star}^{-1}\star_\eps\Lop_{+,\eps},
\qquad
\mathsf V_\eps^\dagger\star_\eps\mathsf V_\eps
=
\mathsf V_\eps\star_\eps\mathsf V_\eps^\dagger
=
I_2+O(\eps^2).
\label{eq:projector-frame-transformation}
\equationalias{eq:projector-frame-star-unitarity}
\end{equation}
Only the principal part is necessarily pointwise unitary. Section~\ref{sec:g1}
derives the corresponding inhomogeneous generator transformation law.

\subsection{Operator-Level Reconstruction}
\label{sec:projector-reconstruction}

After smooth microlocal cutoff, define
\begin{equation}
\widehat{\Pop}_{+,\eps}
=
\operatorname{Op}^{\mathrm W}_{\eps}(\Pop_{+,\eps}),
\qquad
\widehat{\Rop}_{+,\eps}
=
\operatorname{Op}^{\mathrm W}_{\eps}(\Rop_{+,\eps}),
\qquad
\widehat{\Lop}_{+,\eps}
=
\operatorname{Op}^{\mathrm W}_{\eps}(\Lop_{+,\eps}).
\label{eq:projector-quantized-operators}
\end{equation}
For a field microlocalized to the retained neighborhood, impose the
approximate forward-range condition in the first relation below. The
associated reduced amplitude and reconstruction then satisfy
\begin{equation}
\widehat{\Pop}_{+,\eps}F=F+O(\eps^2),
\qquad
a_+:=\widehat{\Lop}_{+,\eps}F,
\qquad
F=\widehat{\Rop}_{+,\eps}a_++O(\eps^2).
\label{eq:projector-field-initialization}
\equationalias{eq:projector-reduced-amplitude}
\equationalias{eq:projector-field-reconstruction}
\end{equation}
The remainder is understood in the fixed-range \(L^2\)-based field norm described
in Text S3.5. Thus
\(\widehat{\Pop}_{+,\eps}\) is an approximate flux-self-adjoint projector onto
a dynamically almost-invariant forward subspace at the retained generator order.
Estimating finite-range leakage or accumulated dynamical error requires
an evolution-residual bound in addition to this algebraic reconstruction.

\subsection{A global positive-flux frame and explicit conditioning}
\label{sec:global-positive-frame}

The four-field axial metric has signature $(2,2)$, so the retained positive
rank-two space is maximal positive. Classical positive-subspace graph
geometry \cite{Gheondea1988} then supplies a global frame in the fixed
Cartesian chart. Anisotropic Maxwell wave splitting and impedance graphs
also have an established operator literature \cite{Jonsson2009}.
Here these structures give explicit conditioning for the first-order
Maxwell--Wigner construction.

Use fixed impedance-balanced component units and a constant overall flux
normalization so $\Xi^2=I_4$. Let $U_+$ be any constant Euclidean orthonormal
basis of the $+1$ eigenspace of $\Xi$, and write $P=P_+^{[0]}$.
If $c>0$ is a uniform positive Rayleigh margin in these units, define
\begin{equation}
 A=U_+^\dagger P U_+\ge I_2,\qquad
 R_0=PU_+A^{-1/2},\qquad L_0=R_0^\dagger\Xi.
 \label{eq:global-positive-frame}
\end{equation}
The positive square root fixes a smooth global gauge, including internal
ordinary--extraordinary degeneracy. It satisfies $L_0R_0=I_2$ and $R_0L_0=P$.
The complement is uniformly negative, with the same guaranteed margin.
Both principal restrictions are self-adjoint in their definite flux metrics;
the complete principal spectrum is consequently real and diagonalizable on
this admitted region.

For the structured Sylvester block $B=QBP$, $Q=I_4-P$, the external gap $g$
and positive margin give the following bounds. Here $\mathcal S$ is
the external Sylvester map of the two principal spectral restrictions,
$\|\cdot\|_2$ is the Euclidean vector norm or its induced matrix norm,
and $\|\cdot\|_F$ is the Frobenius matrix norm:
\begin{equation}
 \|P\|_2\le c^{-1},\qquad \|R_0\|_2\le c^{-1/2},\qquad
 \|\mathcal S^{-1}B\|_F\le{\|B\|_F/\bigl(cg\bigr)}.
 \label{eq:global-conditioning}
\end{equation}
The last bound is in the ambient Frobenius norm of the structured block.
It uses positive type in addition to spectral separation. The explicit
symmetrizer, with $H_0=\Hop^{[0]}$ the principal balanced range matrix, is
\begin{equation}
 M=\Xi(2P-I_4)>0,\qquad MH_0=H_0^\dagger M.
 \label{eq:global-symmetrizer}
\end{equation}
Supplementary Material Text S12 proves these statements and constructs a
global first-order star frame by projecting $R_0$ with $P_{+,\varepsilon}$
and normalizing its star Gram matrix. All inverses use the external gap and
positive margin; an internal modal gap is unnecessary. The global frame can
have nonzero connection and curvature. The fixed-positive-plane projection
used in our numerical implementation is a realization of this
construction. Section~\ref{sec:global-frame-benchmark} tests its conditioning
and a finite-dimensional residual bound for physical cross-frequency coherence.

\section{Effective Forward Generator}
\label{sec:g1}

Section~\ref{sec:projector} constructed the dynamic star-superadiabatic
projector \(\Pop_{+,\eps}\) and local flux-normalized star-biorthogonal
frames \(\Rop_{+,\eps}\), \(\Lop_{+,\eps}\). We now derive the
two-component forward generator for \(d\in\{1,2\}\), leaving the complete
explicit \(d=2\) ordered-Maxwell coefficient \(\Dop^{[1]}\) to
Section~\ref{sec:2d}. The full star expansion, anti-Hermiticity proof, covariance cancellation, Kato-frame
construction, and dimensional consistency check are given in Supplementary Material Text S4.

\subsection{Reduced Generator and Intertwining}
\label{sec:g1-intertwining}

Following the projected-symbol and connection structure of multicomponent
semiclassical effective dynamics
\cite{LittlejohnFlynn1991,EmmrichWeinstein1996,PanatiSpohnTeufel,RuizDodin2017,DodinEtAl2019I}, define
\begin{equation}
\Gop_{+,\eps}
:=
\Lop_{+,\eps}\star_\eps\Dop_\eps\star_\eps\Rop_{+,\eps}
-
\eps\Lop_{+,\eps}\star_\eps\partial_S\Rop_{+,\eps}.
\label{eq:g1-definition}
\end{equation}
The factor \(\eps\) is fixed by the normalized Maxwell equation
\eqref{eq:maxwell-normalized-evolution}.

The dynamic projector condition \eqref{eq:projector-dynamic-invariance}, the
star-range identities in
Equation~\eqref{eq:projector-frame-biorthogonality}, and differentiation of
\(\Pop_{+,\eps}\star_\eps\Rop_{+,\eps}
=\Rop_{+,\eps}+O(\eps^2)\) give
\begin{equation}
\Dop_\eps\star_\eps\Rop_{+,\eps}
-\eps\partial_S\Rop_{+,\eps}
-\Rop_{+,\eps}\star_\eps\Gop_{+,\eps}
=
O(\eps^2).
\label{eq:g1-intertwining}
\end{equation}
For a solution \(F(S)\) of
Equation~\eqref{eq:maxwell-normalized-evolution} satisfying
Equation~\eqref{eq:projector-field-initialization} throughout the stated
fixed-range microlocalized interval, let
\(a_+=\widehat{\Lop}_{+,\eps}F\). Weyl quantization of the intertwining
identity and reconstruction \eqref{eq:projector-field-reconstruction} yield
\begin{equation}
\widehat{\Gop}_{+,\eps}
:=
\operatorname{Op}^{\mathrm W}_\eps(\Gop_{+,\eps}),
\qquad
\eps\partial_Sa_+
=
\widehat{\Gop}_{+,\eps}a_+
+\rho_{+,\eps},
\qquad
\|\rho_{+,\eps}\|_{L^2}
\le C\eps^2\|a_+\|_{L^2}.
\label{eq:g1-reduced-equation}
\equationalias{eq:g1-quantized-generator}
\end{equation}
The remainder uses the same cutoffs, bounded symbol class, and conditional
fixed-range interpretation as Section~\ref{sec:projector-reconstruction};
persistence of the retained-subspace condition from initial data alone is not
asserted.

\subsection{Principal and Complete First-Order Generator}
\label{sec:g1-principal}
\label{sec:g1-first-order}

Expand
\begin{equation}
\Gop_{+,\eps}
=
\Gop_+^{[0]}+\eps\Gop_+^{[1]}+O(\eps^2),
\qquad
\Gop_+^{[0]}
=
\Lop_+^{[0]}\Dop^{[0]}\Rop_+^{[0]}
=
i\mathsf h_+^{[0]},
\qquad
\mathsf h_+^{[0]}
=
\Lop_+^{[0]}\Hop^{[0]}\Rop_+^{[0]}.
\label{eq:g1-expansion}
\equationalias{eq:g1-principal-generator}
\end{equation}
Flux self-adjointness of \(\Hop^{[0]}\) and principal frame normalization give
\begin{equation}
\mathsf h_+^{[0]\dagger}=\mathsf h_+^{[0]},
\qquad
\Gop_+^{[0]\dagger}=-\Gop_+^{[0]}.
\label{eq:g1-principal-antihermitian}
\end{equation}
Away from internal ordinary/extraordinary degeneracy, a local eigenframe gives
\(\mathsf h_+^{[0]}=\operatorname{diag}(\beta_1/k_*,\beta_2/k_*)\).
At degeneracy, the smooth rank-two description remains valid without a global
mode ordering or an internal-gap denominator.

Expanding Equation~\eqref{eq:g1-definition} gives the complete six-term
coefficient
\begin{equation}
\begin{aligned}
\Gop_+^{[1]}
={}&
\underbrace{\Lop_+^{[1]}\Dop^{[0]}\Rop_+^{[0]}}_{\mathsf T_1}
+
\underbrace{\Lop_+^{[0]}\Dop^{[1]}\Rop_+^{[0]}}_{\mathsf T_2}
+
\underbrace{\Lop_+^{[0]}\Dop^{[0]}\Rop_+^{[1]}}_{\mathsf T_3}
\\
&+
\underbrace{{\bigl(i/2\bigr)}\Lop_+^{[0]}
\Poi{\Dop^{[0]}}{\Rop_+^{[0]}}}_{\mathsf T_4}
+
\underbrace{{\bigl(i/2\bigr)}
\Poi{\Lop_+^{[0]}}{\Dop^{[0]}\Rop_+^{[0]}}}_{\mathsf T_5}
+
\underbrace{-\Lop_+^{[0]}\partial_S\Rop_+^{[0]}}_{\mathsf T_6}.
\end{aligned}
\label{eq:g1-six-term}
\end{equation}
Terms \(\mathsf T_1\) and \(\mathsf T_3\) contain the first-order frame
corrections, including embedding and within-cluster gauge components.
\(\mathsf T_2\) is the projected ordered-Maxwell subprincipal coefficient and
carries the explicit mixed-axis sector derived in Section~\ref{sec:2d}.
\(\mathsf T_4\) and \(\mathsf T_5\) are the two Moyal contributions, and
\(\mathsf T_6\) is the range connection. The six terms depend individually on the choice of frame. Their sum gives the frame-covariant physical reduced symbol. Projected-symbol
expansion and polarization connections are established components of
multicomponent wave reduction
\cite{LittlejohnFlynn1991,EmmrichWeinstein1996,PanatiSpohnTeufel,Teufel2003,RuizDodin2017,DodinEtAl2019I}.
Here their complete first-order sum is evaluated for the exactly ordered
positive-flux Maxwell operator.

For interpretation, define
\begin{equation}
\mathsf A_\mu^{[0]}
:=
\Lop_+^{[0]}\partial_\mu\Rop_+^{[0]},
\qquad
\mu\in\{S,X_\alpha,\kappa_\alpha\},
\qquad
\mathsf A_\mu^{[0]\dagger}
=
-\mathsf A_\mu^{[0]},
\qquad
\mathsf T_6=-\mathsf A_S^{[0]}.
\label{eq:g1-principal-connections}
\equationalias{eq:g1-connection-antihermitian}
\equationalias{eq:g1-T6}
\end{equation}
Text S4.1--S4.3 gives the complete expansion, associativity identity, and
gauge dependence.

\subsection{Lossless Balance and Frame Covariance}
\label{sec:g1-flux}
\label{sec:g1-covariance}

In the collisionless model,
\begin{equation}
\Dop_\eps^{\dgX}
=
-\Dop_\eps+O(\eps^2),
\qquad
\Gop_{+,\eps}^{\dagger}
=
-\Gop_{+,\eps}+O(\eps^2),
\qquad
\Gop_+^{[1]\dagger}
=
-\Gop_+^{[1]}.
\label{eq:g1-generator-antihermitian}
\equationalias{eq:g1-D-flux-skew}
\equationalias{eq:g1-coefficient-antihermitian}
\end{equation}
The mechanism is adjoint reversal together with differentiated star-frame
normalization; Text S4.4 gives the proof without assigning invariant meaning
to the individual six terms. Consequently,
\begin{equation}
\eps\partial_S\|a_+\|_{L^2}^2
=
O(\eps^2)\|a_+\|_{L^2}^2,
\qquad
\mathcal P_s[F]
=
{\bigl(1/4\bigr)}\|a_+\|_{L^2}^2
+
O(\eps^2)\|a_+\|_{L^2}^2.
\label{eq:g1-reduced-power-balance}
\end{equation}
The second relation combines the field-flux normalization
\eqref{eq:maxwell-flux-metric} with the star-frame normalization
\eqref{eq:projector-frame-flux-normalization}. These are fixed-range retained-order
statements, not uniform error estimates over ranges growing like \(\eps^{-1}\).

For a smooth star-invertible reduced-coordinate change,
\begin{equation}
\Rop_{+,\eps}'
=
\Rop_{+,\eps}\star_\eps\mathsf V_\eps,
\qquad
\Lop_{+,\eps}'
=
\mathsf V_{\eps,\star}^{-1}\star_\eps\Lop_{+,\eps},
\qquad
a_+'
=
\operatorname{Op}^{\mathrm W}_\eps
(\mathsf V_{\eps,\star}^{-1})a_+
+O(\eps^2).
\label{eq:g1-frame-change}
\equationalias{eq:g1-amplitude-transformation}
\end{equation}
When both the primed and unprimed frames are flux normalized,
\(\mathsf V_\eps\) is additionally star-unitary through the retained order,
as in Equation~\eqref{eq:projector-frame-transformation}.
Direct substitution in the generator definition gives the full inhomogeneous law
\begin{equation}
\Gop_{+,\eps}'
=
\mathsf V_{\eps,\star}^{-1}
\star_\eps\Gop_{+,\eps}\star_\eps\mathsf V_\eps
-
\eps\mathsf V_{\eps,\star}^{-1}
\star_\eps\partial_S\mathsf V_\eps
+O(\eps^2).
\label{eq:g1-generator-covariance}
\end{equation}
The second term is required for covariance under an \(S\)-dependent
polarization frame. Text S4.5 gives the complete cancellation and the corresponding
range-connection transformation.

A local Kato-parallel principal frame may be chosen
\cite{Kato1950} with
\begin{equation}
\partial_S\Rop_+^{[0]}
=
[\partial_S\Pop_+^{[0]},\Pop_+^{[0]}]\Rop_+^{[0]},
\qquad
\Lop_+^{[0]}\partial_S\Rop_+^{[0]}=0.
\label{eq:g1-horizontal-frame}
\end{equation}
In this frame \(\mathsf T_6=0\), but range dependence remains in
\(\Pop_+^{[1]}\), \(\Rop_+^{[1]}\), \(\Lop_+^{[1]}\), and
\(\Gop_+^{[0]}(\Xv,\kv,S;\omega)\).

\subsection{Dimensional Form and Structural Limits}
\label{sec:g1-handoff}

The dimensional generator is
\begin{equation}
\Gop_{+,\mathrm{phys}}
=
k_*\Gop_{+,\eps}
=
k_*\Gop_+^{[0]}
+
k_*\eps\Gop_+^{[1]}
+
O(k_*\eps^2).
\label{eq:g1-physical-scaling}
\end{equation}
Under the same retained-subspace condition,
\begin{equation}
\partial_sa_+
=
\operatorname{Op}^{\mathrm W}(\Gop_{+,\mathrm{phys}})a_+
+
\rho_{+,\mathrm{phys}},
\qquad
\|\rho_{+,\mathrm{phys}}\|_{L^2}
\le
Ck_*\eps^2\|a_+\|_{L^2}.
\label{eq:g1-physical-equation}
\end{equation}
The dimensional first-order correction is \(k_*\eps\Gop_+^{[1]}\); a
physical implementation coefficient already containing this factor is not
multiplied by another \(\eps\). The normalized range term becomes
\(-\Lop_+^{[0]}\partial_s\Rop_+^{[0]}\).

In a homogeneous medium a constant flux-normalized frame makes every first-order
term vanish. In an \(S\)-independent medium, \(\mathsf T_6\) can vanish while
transverse subprincipal and Moyal terms remain. In a transversely homogeneous
but range-dependent medium, \(\Dop^{[1]}\) and the transverse Moyal terms vanish,
while dynamic projector and frame corrections may remain. The range connection
alone therefore does not exhaust range-dependent first-order physics.

Section~\ref{sec:2d} now supplies the complete two-transverse
\(\Dop^{[1]}\) and its flux identity; Section~\ref{sec:wigner} evaluates the
completed generator independently at \(\omega_1\) and \(\omega_2\) on the
common physical phase-space chart.

\subsection{A controlled correspondence with vector-wave reduction}
\label{sec:dodin-correspondence}

The projected-symbol calculus and polarization connection are established
parts of vector-wave reduction \cite{RuizDodin2017,DodinEtAl2019I}.
An explicit common case fixes the relation between their active-mode
normalization and the axial-flux normalization used here. Set
\(p_S=-i\eps\partial_S\) and define the dispersion operator
\begin{equation}
 \widehat{\mathcal K}
 =\Xii\bigl(p_S-\widehat{\Hop}_\eps\bigr),
 \qquad \Hop_\eps=-i\Dop_\eps.
 \label{eq:dodin-hermitian-dispersion}
\end{equation}
Because \(\Xii\) is constant and \(\Hop_\eps\) is flux-self-adjoint,
\(\widehat{\mathcal K}\) is an ordinary Hermitian dispersion operator
through the retained order, with the same null equation as the Maxwell
range equation. It can therefore be used as the input to the general
vector-wave theory of \cite{DodinEtAl2019I}; its component metric is
Euclidean, whereas its axial velocity matrix carries the flux information.

Consider transverse homogeneity, \(\kv=0\), and a smooth isolated
positive-flux principal cluster with one eigenvalue \(b(S)\) of multiplicity
two. Write \(R=\Rop_+^{[0]}\), \(L=R^\dagger\Xii\), so that
\(\Hop^{[0]}R=bR\), \(LR=I_2\), and set \(A=LR'\), where a prime denotes
\(\partial_S\). The ordered transverse coefficient \(\Dop^{[1]}\) and
transverse Poisson brackets vanish. The two first-order frame terms in
Equation~\eqref{eq:g1-six-term} cancel by frame normalization and
\(\mathsf h_+^{[0]}=bI_2\). Consequently,
\begin{equation}
 \Gop_{+,\eps}=ibI_2-\eps A+O(\eps^2),
 \qquad u'=-Au,
 \label{eq:dodin-mwt-common-case}
\end{equation}
where the rapid phase \(\exp(i\theta/\eps)\), \(\theta'=b\), has been
removed from the reduced amplitude. Fixed component units are understood
in the Euclidean normalizations below.

Define
\begin{equation}
 C=(R^\dagger R)^{-1/2},\quad E=RC,\quad
 \alpha=C^{-1}u,\quad
 V=E^\dagger\Xii E=C^2,\quad Z=E^\dagger\Xii E'.
 \label{eq:dodin-normalization-map}
\end{equation}
Then \(E^\dagger E=I_2\), and \(E\) spans the zero-eigenvalue active
space of \(\mathcal K_0=\Xii(bI_4-\Hop^{[0]})\).
Equation~(172) of \cite{DodinEtAl2019I}, specialized to this lossless
Cartesian problem with zero active eigenvalues, becomes
\begin{equation}
 -i\eps V\alpha'-{\bigl(i\eps/2\bigr)}V'\alpha=U\alpha,
 \qquad U=\eps{\bigl(Z^\dagger-Z\bigr)/\bigl(2i\bigr)},
 \label{eq:dodin-active-common-case}
\end{equation}
where the expression for \(U\) follows from their Equation~(170).
Since \(V'=Z+Z^\dagger\) and \(Z=CAC+CC'\), its left and right sides
combine to give
\begin{equation}
 V\alpha'+Z\alpha=C(u'+Au)=0,
 \qquad \alpha^\dagger V\alpha=u^\dagger u.
 \label{eq:dodin-connection-match}
\end{equation}
Thus the amplitude dynamics and axial flux agree. For the dispersion sign
in Equation~\eqref{eq:dodin-hermitian-dispersion}, their signed action
current is \(-\alpha^\dagger V\alpha\); the positive physical axial power
is one quarter of \(\alpha^\dagger V\alpha\).

Matching the physical field also requires the first-order passive
embedding. Put \(Q=I_4-RL\), and let \(H_Q\) be the restriction of
\(\Hop^{[0]}\) to \(\operatorname{Ran}Q\). The flux-orthogonal embedding
and the Euclidean-orthogonal passive embedding of their Equation~(163) are,
respectively,
\begin{equation}
 W_M=i(b-H_Q)^{-1}QR',\qquad
 W_D=i\mathcal K_0^+\Xii QR',\qquad
 W_M=W_D-RLW_D,
 \label{eq:dodin-embedding-map}
\end{equation}
where \(\mathcal K_0^+\) is the Hermitian pseudoinverse, zero on the active
space. Both embeddings solve the same excluded-space equation. With
\(\alpha_D=C^{-1}(I_2-\eps LW_D)u\), the reconstructed tangential fields obey
\begin{equation}
 e^{i\theta/\eps}(R+\eps W_M)u
 =e^{i\theta/\eps}(E\alpha_D+\eps W_Du)+O(\eps^2).
 \label{eq:dodin-field-match}
\end{equation}
The common longitudinal reconstruction
\eqref{eq:longitudinal-solution} then supplies the same electric and
magnetic fields. The identities hold through the retained order. An accumulated propagation
error estimate additionally requires stability and remainder control.

A concrete Maxwell example is normal incidence in a stratified isotropic
dielectric \(\varepsilon_r=n(S)^2I_3\), with \(n>0\). Set
\begin{equation}
 \mathcal Y=n/Z_0,\qquad b=\omega n/(ck_*),\qquad
 R_\pm={\bigl(1/\sqrt{2\mathcal Y}\bigr)}\begin{pmatrix}I_2\\\pm \mathcal Y J\end{pmatrix}.
 \label{eq:dodin-isotropic-frames}
\end{equation}
Then \(A=0\) and
\(W_M=-i\mathcal Y'R_-/(4b\mathcal Y)\); both reductions yield the same slaved
first-order excluded-branch admixture and constant leading slow amplitude.

This common-case correspondence supplies the normalization and reconstruction
map for the general Hermitian-dispersion formulation.
Section~\ref{sec:comparison-full-transverse-parent} additionally connects
the full electric Maxwell parent in Section~VI of \citeA{DodinEtAl2019I}
to the present ordered range operator and recovers the mixed transverse
coefficient. Section~\ref{sec:finite-magnetized-comparison} additionally
evaluates the finite-magnetization first-order generator and field map on
separated sheets. A retained cluster with \(O(1)\) internal axial splitting
uses separate branch phases there; the final quasioptical near-resonant
common-carrier truncation requires its own shared ordering.

\section{Two-Transverse-Dimensional Formulation}
\label{sec:2d}

Both transverse canonical position--wavevector pairs are retained together
with the range coordinate. The
one-transverse specialization is obtained only when the retained coefficients
are independent of the second transverse coordinate and the propagated
spectral support has zero wavevector component in that direction.

Sections~\ref{sec:projector} and~\ref{sec:g1} were formulated for general
retained transverse dimension \(d\in\{1,2\}\), with the ordered-Maxwell
subprincipal coefficient \(\Dop^{[1]}\) left abstract. This section supplies
its complete explicit form for two retained transverse coordinates. The result
has three purposes: it identifies the mixed momentum-dependent sector that is
absent from additive one-dimensional reductions, verifies the first-order
flux-skew-adjointness required in
Equations~\eqref{eq:projector-H-flux-selfadjoint} and
\eqref{eq:g1-generator-antihermitian}, and recovers the one-transverse
coefficient \eqref{eq:D1-1D} exactly. Supplementary Material Text S5 gives
the complete sandwich-level calculation, component assembly, entrywise flux
proof, and detailed one-transverse reduction.

Throughout this section, write
\begin{equation}
  \Xv=(X_1,X_2)^{\mathsf T},
  \qquad
  \kv=(\kappa_1,\kappa_2)^{\mathsf T},
  \qquad
  \partial_\alpha:=\partial_{X_\alpha},
  \quad \alpha\in\{1,2\}.
  \label{eq:2d-coordinates}
\end{equation}
The field-component order remains
\(F=(E_1,E_2,H_1,H_2)^{\mathsf T}\); on the Cartesian chart used in
Section~\ref{sec:maxwell},
\(E_1=E_x\), \(E_2=E_y\), \(H_1=H_x\), and \(H_2=H_y\).
The normalized variables use the common frequency-independent scales fixed in
Equation~\eqref{eq:normalized-variables}. The dielectric coefficients retain
their dependence on \((\Xv,S;\omega)\), which is suppressed where no ambiguity
results.

\subsection{Ordered-to-Weyl Identity for Two Transverse Derivatives}
\label{sec:2d-sandwich}

The ordered Maxwell block \(A_{EH}\) in
Equation~\eqref{eq:ordered-blocks-a} contains the mixed derivative sandwiches
that supply the first-order contribution omitted by an additive
one-transverse lift. Let \(a\) be a smooth scalar coefficient.
Using the standard Weyl-symbol composition formula for ordered differential
operators \cite{Zworski2012}, the exact symbol of the degree-two operator
\(\eps^2\partial_\alpha\circ a\circ\partial_\beta\) is
\begin{equation}
\begin{aligned}
  \sigma_{\mathrm W}
  \!\left[\eps^2\partial_\alpha\circ a\circ\partial_\beta\right]
  ={}&
  -a\kappa_\alpha\kappa_\beta
  +{i\eps/2}
  \left[
    (\partial_\alpha a)\kappa_\beta
    -(\partial_\beta a)\kappa_\alpha
  \right]
  \\
  &-{\bigl(\eps^2/4\bigr)}\partial_\alpha\partial_\beta a .
\end{aligned}
  \label{eq:2d-mixed-sandwich-weyl}
\end{equation}
The expansion terminates at second order because the ordered symbol is
quadratic in transverse momentum. For \(\alpha=\beta\), the term linear in
\(\eps\) cancels identically. For \(\alpha\ne\beta\), the antisymmetric
combination in the second term is generally nonzero. The final term in
Equation~\eqref{eq:2d-mixed-sandwich-weyl} belongs to the unretained
second-order coefficient and is not part of \(\Dop^{[1]}\).
Applying this standard identity to the exactly ordered transverse-Maxwell
blocks yields the Maxwell-specific first-order coefficient below.

The same mixed-derivative calculus appears in the quasioptical construction
of \citeA{DodinEtAl2019I}. Here longitudinal Schur elimination places its
antisymmetric contribution in the electric--magnetic identity block of the
ordered Maxwell range operator.

For \(d=2\), the Poisson bracket used in the projector, frame, and generator
formulas is the specialization of Equation~\eqref{eq:projector-star-product},
\begin{equation}
  \Poi{A}{B}_{2\mathrm D}
  =
  \partial_1A\,\partial_{\kappa_1}B
  -\partial_{\kappa_1}A\,\partial_1B
  +
  \partial_2A\,\partial_{\kappa_2}B
  -\partial_{\kappa_2}A\,\partial_2B.
  \label{eq:2d-poisson-bracket}
\end{equation}
No additional canonical pair or frequency derivative is introduced.

\subsection{Complete First-Order Two-Transverse Coefficient}
\label{sec:2d-coefficient}

Introduce the shorthand
\begin{equation}
  a:=\varepsilon_{ss}^{-1},
  \qquad
  p:=\varepsilon_{s1},
  \qquad
  q:=\varepsilon_{s2},
  \qquad
  r:=\varepsilon_{1s},
  \qquad
  t:=\varepsilon_{2s}.
  \label{eq:2d-coefficient-shorthand}
\end{equation}
Applying the Weyl identity~\eqref{eq:2d-mixed-sandwich-weyl} to the
derivative-before-coefficient terms in \(A_{EE}\), the mixed sandwiches in
\(A_{EH}\), and the coefficient-before-derivative terms in \(A_{HH}\) from
Equations~\eqref{eq:ordered-blocks-a}--\eqref{eq:ordered-blocks-b} gives the
Maxwell-specific two-transverse first-order coefficient
\begin{equation}
  \Dop_{(2\mathrm D)}^{[1]}
  =
  \begin{pmatrix}
    -{\bigl(1/2\bigr)}\partial_1(ap)
      & -{\bigl(1/2\bigr)}\partial_1(aq)
      & \mathcal M_{12}
      & 0
    \\
    -{\bigl(1/2\bigr)}\partial_2(ap)
      & -{\bigl(1/2\bigr)}\partial_2(aq)
      & 0
      & \mathcal M_{12}
    \\
    0
      & 0
      & +{\bigl(1/2\bigr)}\partial_2(at)
      & -{\bigl(1/2\bigr)}\partial_1(at)
    \\
    0
      & 0
      & -{\bigl(1/2\bigr)}\partial_2(ar)
      & +{\bigl(1/2\bigr)}\partial_1(ar)
  \end{pmatrix},
  \label{eq:2d-complete-D1}
\end{equation}
where
\begin{equation}
  \mathcal M_{12}
  :=
  {k_*/\bigl(2\omega\epsilon_0\bigr)}
  \left[
    (\partial_1a)\kappa_2
    -(\partial_2a)\kappa_1
  \right].
  \label{eq:2d-mixed-sector}
\end{equation}
The factor \(k_*\) is required because
Equation~\eqref{eq:2d-complete-D1} is the normalized coefficient in
\(\Dop_\eps=\Dop^{[0]}+\eps\Dop^{[1]}+O(\eps^2)\), rather than the
dimensional implementation-level correction. It is the same common reference
wavenumber at every carrier frequency.

In block form,
\begin{equation}
  \Dop_{(2\mathrm D)}^{[1]}
  =
  \begin{pmatrix}
    \mathsf A & \mathsf B\\
    0 & \mathsf C
  \end{pmatrix},
  \qquad
  \mathsf B=\mathcal M_{12}I_2,
  \label{eq:2d-D1-block-form}
\end{equation}
with
\begin{equation}
  \mathsf A
  =
  -{\bigl(1/2\bigr)}
  \begin{pmatrix}
    \partial_1(ap) & \partial_1(aq)\\
    \partial_2(ap) & \partial_2(aq)
  \end{pmatrix},
  \qquad
  \mathsf C
  =
  {\bigl(1/2\bigr)}
  \begin{pmatrix}
    \partial_2(at) & -\partial_1(at)\\
    -\partial_2(ar) & \partial_1(ar)
  \end{pmatrix}.
  \label{eq:2d-D1-AC-blocks}
\end{equation}
Here \(\mathsf A\), \(\mathsf B\), and \(\mathsf C\) are respectively the
electric--electric, electric--magnetic, and magnetic--magnetic first-order
blocks; the magnetic--electric block has no first-order ordering correction.
The remaining ordered terms contribute only to the principal coefficient:
local constitutive products contain no transverse derivative, the vacuum
second-derivative term in \(A_{HE}\), Equation~\eqref{eq:ordered-blocks-b},
has constant coefficients, and the same-axis sandwich contributions have no
first-order Weyl term by Equation~\eqref{eq:2d-mixed-sandwich-weyl}.

\subsection{Mixed Sector and Failure of an Additive One-Transverse Lift}
\label{sec:2d-mixed-interpretation}

Define the additive axiswise part by setting
\(\mathcal M_{12}=0\) in Equation~\eqref{eq:2d-complete-D1}. The difference
between the complete and additive coefficients is
\begin{equation}
  \Dop_{\mathrm{mix}}^{[1]}
  =
  \mathcal M_{12}
  \begin{pmatrix}
    0&0&1&0\\
    0&0&0&1\\
    0&0&0&0\\
    0&0&0&0
  \end{pmatrix}.
  \label{eq:2d-D1-mixed-matrix}
\end{equation}
Thus an \(X_1\)-only derivation plus an \(X_2\)-only derivation omits the
entire mixed block. The omission cannot be repaired by relabeling or adding the
two one-transverse formulas because \(\mathcal M_{12}\) requires both
transverse canonical pairs simultaneously. This gives an explicit
Maxwell coefficient and a check on dimensional lifting. Its recovery from
the full electric Maxwell parent of \citeA{DodinEtAl2019I} is shown in
Section~\ref{sec:comparison-full-transverse-parent}; the Weyl-composition
identity in Equation~\eqref{eq:2d-mixed-sandwich-weyl} is standard.

The mixed scalar can be written as the signed transverse cross product
\begin{equation}
  \mathcal M_{12}
  =
  {k_*/\bigl(2\omega\epsilon_0\bigr)}
  \left(\nabla_{\Xv}a\times\kv\right)_s,
  \qquad
  \left(\nabla_{\Xv}a\times\kv\right)_s
  :=(\partial_1a)\kappa_2-(\partial_2a)\kappa_1.
  \label{eq:2d-mixed-cross-product}
\end{equation}
The subscript \(s\) denotes the axial component associated with the oriented
transverse plane.
Under a proper rotation \(R\in SO(2)\) of the physical transverse axes,
\(\nabla_{\Xv}a\) and \(\kv\) transform by the same \(R\), so
\[
  (R\nabla_{\Xv}a\times R\kv)_s
  =
  (\nabla_{\Xv}a\times\kv)_s .
\]
With \(\mathcal R=\operatorname{diag}(R,R)\) acting on
\((\mathbf E_\perp,\mathbf H_\perp)\), the complete first-order coefficient
transforms as
\(\Dop_{(2\mathrm D)}^{[1]\prime}
=\mathcal R\Dop_{(2\mathrm D)}^{[1]}\mathcal R^{\mathsf T}\).
Thus the full coefficient and the activation condition are coordinate covariant,
although the bookkeeping labels ``axiswise'' and ``mixed'' depend on the chosen
transverse basis. Text S5 gives the block-level check. The sector is odd in transverse momentum and vanishes when
\(a\) is constant, when \(\nabla_{\Xv}a\) is parallel to \(\kv\), or under
either strict one-transverse reduction. It is an ordered-to-Weyl correction
generated by the spatially varying longitudinal Schur complement.
In the reduced generator, it appears explicitly in the projected subprincipal
term \(\mathsf T_2\) of Equation~\eqref{eq:g1-six-term}. The complete
\(\Dop_{(2\mathrm D)}^{[1]}\) also enters \(\Pop_+^{[1]}\) through the
projector driver \eqref{eq:projector-offdiagonal-driver}, and thereby enters
the first-order frame corrections through Section~\ref{sec:projector-frames}.

\subsection{First-Order Flux-Skew-Adjointness}
\label{sec:2d-flux}

For the collisionless Hermitian dielectric tensor,
\(a\in\mathbb R\), \(r=p^*\), and \(t=q^*\). Consequently,
\(\mathcal M_{12}\in\mathbb R\). Using the transverse rotation matrix \(J\)
from Equation~\eqref{eq:block-decomposition}, the lower-right block in
Equation~\eqref{eq:2d-D1-AC-blocks} obeys
\begin{equation}
  \mathsf C=J\mathsf A^\dagger J.
  \label{eq:2d-AC-flux-relation}
\end{equation}
The flux metric \eqref{eq:flux-metric} has the corresponding block form
\begin{equation}
  \Xii
  =
  \begin{pmatrix}
    0 & -J\\
    J & 0
  \end{pmatrix}.
  \label{eq:2d-Xi-block-form}
\end{equation}
Substitution of Equations~\eqref{eq:2d-D1-block-form},
\eqref{eq:2d-D1-AC-blocks}, \eqref{eq:2d-AC-flux-relation}, and
\eqref{eq:2d-Xi-block-form} gives
\begin{equation}
\begin{aligned}
  \Dop_{(2\mathrm D)}^{[1]\dagger}\Xii
  +\Xii\Dop_{(2\mathrm D)}^{[1]}
  &=
  \begin{pmatrix}
    0
      & -\mathsf A^\dagger J-J\mathsf C\\
    \mathsf C^\dagger J+J\mathsf A
      & -\mathsf B^\dagger J+J\mathsf B
  \end{pmatrix}
  \\
  &=0.
\end{aligned}
  \label{eq:2d-D1-flux-skew}
\end{equation}
Therefore
\begin{equation}
  \left(\Dop_{(2\mathrm D)}^{[1]}\right)^{\dgX}
  =-\Dop_{(2\mathrm D)}^{[1]},
  \qquad
  \left(\Hop_{(2\mathrm D)}^{[1]}\right)^{\dgX}
  =\Hop_{(2\mathrm D)}^{[1]},
  \quad
  \Hop_{(2\mathrm D)}^{[1]}=-i\Dop_{(2\mathrm D)}^{[1]}.
  \label{eq:2d-H1-flux-selfadjoint}
\end{equation}
This verifies the two-transverse flux identity used in
Sections~\ref{sec:projector-flux-structure} and~\ref{sec:g1-flux}. The result applies to a collisionless plasma with a Hermitian dielectric tensor.

\subsection{Exact One-Transverse Reduction}
\label{sec:2d-one-dimensional-reduction}

The one-transverse specialization requires both coefficient independence of the
second coordinate and spectral support on the embedded first-axis line,
\begin{equation}
  \partial_2(\cdot)=0,
  \qquad
  \kappa_2=0.
  \label{eq:2d-one-dimensional-restriction}
\end{equation}
Under Equation~\eqref{eq:2d-one-dimensional-restriction},
\(\mathcal M_{12}=0\) and Equation~\eqref{eq:2d-complete-D1} becomes
\begin{equation}
  \left.
  \Dop_{(2\mathrm D)}^{[1]}
  \right|_{\partial_2=0,\,\kappa_2=0}
  =
  {\bigl(1/2\bigr)}
  \begin{pmatrix}
    -\partial_1(ap) & -\partial_1(aq) & 0 & 0\\
    0 & 0 & 0 & 0\\
    0 & 0 & 0 & -\partial_1(at)\\
    0 & 0 & 0 & +\partial_1(ar)
  \end{pmatrix}
  =
  \Dop_{(1\mathrm D)}^{[1]}.
  \label{eq:2d-to-1d-reduction}
\end{equation}
Identifying
\((p,q,r,t)=(\varepsilon_{sx},\varepsilon_{sy},
\varepsilon_{xs},\varepsilon_{ys})\) reproduces
Equation~\eqref{eq:D1-1D} entry by entry. Restricting only the coefficient
derivatives while retaining \(\kappa_2\ne0\) would not be a one-transverse
reduction and would generally leave a mixed contribution. The \(X_2\)-only
specialization follows from Equation~\eqref{eq:2d-complete-D1} by imposing
\(\partial_1(\cdot)=0\) and \(\kappa_1=0\), while retaining the fixed
field-component ordering.

\subsection{Dimensional formulation}
\label{sec:2d-handoff}

The dimensional first-order correction is
\begin{equation}
  \delta\Dop_{(2\mathrm D),\mathrm{phys}}^{[1]}
  =k_*\eps\Dop_{(2\mathrm D)}^{[1]}.
  \label{eq:2d-physical-D1-scaling}
\end{equation}
Writing the physical transverse variables as
\(\mathbf x_\perp=(x_1,x_2)^{\mathsf T}\) and
\(\mathbf k_\perp=(k_1,k_2)^{\mathsf T}\), the physical mixed entry is
\begin{equation}
  \delta\mathcal M_{12,\mathrm{phys}}
  =
  {\bigl((\partial_{x_1}a)k_2
    -(\partial_{x_2}a)k_1\bigr)/\bigl(2\omega\epsilon_0\bigr)}.
  \label{eq:2d-physical-mixed-sector}
\end{equation}
Equation~\eqref{eq:2d-physical-D1-scaling} is the same normalized-to-physical
mapping used in Equations~\eqref{eq:normalized-range} and
\eqref{eq:g1-physical-scaling}; an implementation-level dimensional correction
must not be multiplied by another explicit \(\eps\).

Section~\ref{sec:results} reports the independent
ordered-to-Weyl extraction, omitted-sector negative controls, and the two-transverse
propagation ordering, convergence and receiver results within their stated finite-model scope. Section~\ref{sec:wigner} next
evaluates the completed single-frequency construction separately at
\(\omega_1\) and \(\omega_2\) on the common physical phase-space chart before
forming the deterministic two-frequency Maxwell--Wigner law.

\subsection{Correspondence with the full electric Maxwell parent}
\label{sec:comparison-full-transverse-parent}

The full electromagnetic parent of \citeA{DodinEtAl2019I} contains the
mixed block derived above. In stationary Cartesian coordinates with a local
dielectric and constant permeability $\mu_0$, their principal symbol in Eq.~(212), with vanishing Cartesian geometric correction and after removal
of a constant overall factor, gives
\begin{equation}
 \widehat{\mathscr D}_E\mathbf E=0,\qquad
 \widehat{\mathscr D}_E=\boldsymbol\varepsilon_r
   -{\bigl(c^2/\omega^2\bigr)}\nabla\times\nabla\times.
 \label{eq:comparison-electric-parent}
\end{equation}
With the $e^{-i\omega t}$ convention,
$\mathbf H=(i\omega\mu_0)^{-1}\nabla\times\mathbf E$ recovers both
curl equations~\eqref{eq:maxwell-curl}. Where $a=\varepsilon_{ss}^{-1}$
exists, longitudinal elimination of these equations gives
Eq.~\eqref{eq:longitudinal-solution} and all four ordered blocks in
Eqs.~\eqref{eq:ordered-blocks-a}--\eqref{eq:ordered-blocks-b}, with both
transverse coordinates retained. In particular, Weyl conversion of the
variable sandwich in $\mathcal A_{EH}$ yields
\begin{equation}
\begin{aligned}
 \delta\mathcal A_{EH}^{[1]}
 &={\bigl(1/\bigl(2\omega\epsilon_0\bigr)\bigr)}
    (\nabla_\perp a\,\mathbf k_\perp^{\mathsf T}
      -\mathbf k_\perp\nabla_\perp a^{\mathsf T})J\\
 &={\bigl(\bigl((\partial_{x_1}a)k_2-(\partial_{x_2}a)k_1\bigr)/\bigl(2\omega\epsilon_0\bigr)\bigr)}I_2.
\end{aligned}
\label{eq:comparison-parent-mixed}
\end{equation}
The first matrix in parentheses equals
$-[(\partial_{x_1}a)k_2-(\partial_{x_2}a)k_1]J$, and $J^2=-I_2$.
The normalization in Eq.~\eqref{eq:2d-physical-D1-scaling} therefore
recovers exactly $\mathcal M_{12}$, including its sign and prefactor.
The two-index sandwich identity also appears in their Eq.~(31).

This calculation establishes a shared electromagnetic parent and identifies
the mixed coefficient as an inherited Maxwell contribution in the ordered
range representation. The electric parent has zero bare subprincipal
coefficient in this Cartesian local-medium specialization, while the
tangential representation has the nonzero block above. The differential
field reconstruction and constraint elimination account for that difference.

Comparison of the final projected generators additionally requires common
carrier phases, a common chart, transformed frames and passive-field
reconstruction. After fixed impedance normalization, the mixed contribution
has relative size $O(\eta q_\perp)$, where
$\eta=(k_0L_{\rm med})^{-1}$, $q_\perp=|\mathbf k_\perp|/k_0$, and
$k_0=\omega/c$. It is first order in $\eta$ at fixed $q_\perp=O(1)$.
Under a further paraxial scaling $\eta=O(\delta^2)$ and total transverse
momentum $q_\perp=O(\delta)$, it is $O(\delta^3)$; a ray chart aligned
with group velocity does not by itself impose the latter momentum condition
in an anisotropic medium. The active-mode and quasioptical orderings of
\citeA{DodinEtAl2019I} [Eqs.~(157)--(164), (175), and (183)] must thus be
matched before comparing their truncated envelope equation with the present
forward-cluster generator. Section~\ref{sec:dodin-correspondence}
establishes the reduced-field correspondence in a controlled homogeneous
transverse specialization. Section~\ref{sec:comparison-reduced-two-transverse}
extends the reduced-generator comparison to a nonhomogeneous two-transverse
isotropic class. Section~\ref{sec:finite-magnetized-comparison} gives the
finite-magnetization first-order map on separated sheets; the final
common-carrier quasioptical truncation additionally requires shared ordering.

\subsection{An internally degenerate two-transverse common class}
\label{sec:comparison-reduced-two-transverse}

A static isotropic dielectric $\varepsilon_r=f(X_1,X_2)I_3$ gives a
nonhomogeneous common class with a degenerate positive-flux pair and a nonzero
mixed block. With $\nu=\omega/(ck_*)$ and
$b=(\nu^2f-|\boldsymbol\kappa|^2)^{1/2}>0$, choose a Euclidean electric
frame $e(\mathbf p)$ perpendicular to $\mathbf p=(\boldsymbol\kappa,p_S)$.
The established electric Weyl reduction \cite{RuizDodin2017,DodinEtAl2019I}
yields
\begin{equation}
 C_E=i\sum_{\alpha=1}^2 f_{,\alpha}e^\dagger e_{,\kappa_\alpha},
 \qquad G_{E1}={\bigl(i\nu^2/\bigl(2b\bigr)\bigr)}C_E\big|_{p_S=b}.
 \label{eq:comparison-isotropic-GE}
\end{equation}
Let $Q_E^{[0]}$ be the principal electric reconstruction from the tangential
state and $T_0=e^\dagger Q_E^{[0]}R$, evaluated at $p_S=b$. The complete
Maxwell generator obeys
\begin{equation}
 G_{E1}T_0-T_0G_{M1}-\{b,T_0\}=0.
 \label{eq:comparison-isotropic-intertwining}
\end{equation}
The first-order amplitude-map coefficient cancels because the shared principal
generator is $ibI_2$. Text S10 derives the electric root, complete Maxwell
coefficient and map, and extends the identity to $Y=\varepsilon y$.
Twelve checks, including nonconstant frames, give maximum residual
$1.93\times10^{-11}$ with second-order derivative refinement. Omitting the
mixed block gives residuals above $1.29\times10^{-3}$. This example provides
an internally degenerate correspondence alongside the separated-sheet
finite-field comparison below.

\subsection{Finite-magnetization generator and reconstruction correspondence}
\label{sec:finite-magnetized-comparison}

On a patch with distinct forward roots, the electric comparison extends to
finite magnetization and material dependence on $(X_1,X_2,S)$. For the
Cartesian electric symbol of \citeA{DodinEtAl2019I}, put
\begin{equation}
 K=\boldsymbol\varepsilon_r+\nu^{-2}
       (\mathbf p\mathbf p^{\mathsf T}-|\mathbf p|^2I_3),\qquad
 Ke_j=\lambda_j e_j,\qquad e_j^\dagger e_j=1,
 \label{eq:finite-electric-symbol}
\end{equation}
where $\nu=\omega/(ck_*)$, $\mathbf p=(\boldsymbol\kappa,\sigma)$ and
$\lambda_j=0$ at $\sigma=b_j$. Assume the electric eigenvalue is simple
and $v_j=\lambda_{j,\sigma}\ne0$ on each selected sheet. The full
phase-space star rotation of \citeA{RuizDodin2017} gives
\begin{equation}
 c_j={i/2}\left[
 e_j^\dagger\{K,e_j\}_{3D}
 +\{e_j^\dagger,\lambda_j\}_{3D}e_j\right],\qquad
 g_{Ej1}=-i\,c_j|_{b_j}/v_j.
 \label{eq:finite-electric-generator}
\end{equation}
Here the bracket includes $(S,\sigma)$ as well as both transverse pairs;
derivatives are taken before restriction to the sheet. Scalar congruence
factorization supplies the axial normalization and root. The electric passive
column and its axial-momentum derivatives supply the reconstructed tangential
embedding, including the first-order axial order-reduction term. Text S11
gives the complete formulas and proof.

Choose the principal Maxwell frame from these physical electric polarizations
with positive flux normalization. If $U_E=R_0+\varepsilon U_{E1}$ is the
independently reconstructed electric embedding, its map to the MWT cluster
frame is
\begin{equation}
 \begin{aligned}
 T_1&=L_0U_{E1}+L_{M1}R_0+{\bigl(i/2\bigr)}\{L_0,R_0\}_T,\\
 G_{M1}+i[\operatorname{diag}(b_1,b_2),T_1]
   &=\operatorname{diag}(g_{E11},g_{E21}).
 \end{aligned}
 \label{eq:finite-cluster-correspondence}
\end{equation}
The map is computed from reconstructed fields rather than fitted to cancel
the Maxwell generator. With finite $Y$ near $0.44$, 64 branch
checks and six cluster checks give maximum finest-step generator residuals
$4.11\times10^{-10}$ and $7.36\times10^{-10}$, respectively. The reconstructed
Maxwell equation has residual $9.23\times10^{-9}$. All decrease by about four
under derivative-step halving. Omitting electric passive reconstruction or
axial order reduction gives cluster defects above $9.7\times10^{-3}$ and
$5.1\times10^{-4}$, respectively.

This establishes retained-order finite-field correspondence on separated
sheets. The branch map contains internal-gap denominators and loses uniformity
at degeneracy; the unsplit global cluster frame remains regular under the
external-gap conditions. Two separated roots generally use distinct carrier
phases. Comparison with the final quasioptical Eq.~(183) of
\citeA{DodinEtAl2019I} additionally requires its common-carrier, close-velocity
and paraxial ordering. Equation~\eqref{eq:finite-cluster-correspondence}
identifies a shared first-order reduction in their general framework.

\section{Deterministic Two-Frequency Maxwell--Wigner Transport}
\label{sec:wigner}

Sections~\ref{sec:g1} and~\ref{sec:2d} complete the single-frequency forward
generator through first order. We now evaluate that construction independently
at two nonzero carrier frequencies and form a phase-referenced deterministic
cross-frequency phase-space state. The two sides share one physical transverse chart and one
frequency-independent normalization, but retain separate dielectric tensors,
projectors, frames, and generators. Supplementary Material Text S6 gives the
complete cross-density, right-action, covariance, invariant, and residual
derivations.

\subsection{Common Chart and Cross-Wigner State}
\label{sec:wigner-common-chart}
\label{sec:wigner-cross-density}

Let \(\omega_1,\omega_2\in I_\omega\) be fixed and use
\begin{equation}
  \Xv={\mathbf x_\perp/L_{\mathrm{med}}},
  \qquad
  \kv={\mathbf k_\perp/k_*},
  \qquad
  S={s/L_{\mathrm{med}}},
  \qquad
  \eps={1/\bigl(k_*L_{\mathrm{med}}\bigr)}.
  \label{eq:wigner-common-normalization}
\end{equation}
The scales \(k_*\) and \(L_{\mathrm{med}}\) are common to both carriers, so
\(\kv\) represents one physical Wigner wavevector rather than two
frequency-normalized momentum coordinates. Frequency-specific charts require
an explicit pullback before acting on one cross state.

For \(j\in\{1,2\}\), define
\begin{equation}
\begin{gathered}
  \Gop_j
  :=
  \Gop_{+,\eps}(\Xv,\kv,S;\omega_j),
  \qquad
  \widehat{\Gop}_j
  :=
  \operatorname{Op}^{\mathrm W}_{\eps}(\Gop_j),
  \\
  \eps\partial_Sa_j
  =
  \widehat{\Gop}_ja_j+\rho_j,
  \qquad
  \|\rho_j\|_{L^2}
  \le C_j\eps^2\|a_j\|_{L^2}.
\end{gathered}
  \label{eq:wigner-frequency-generators}
  \equationalias{eq:wigner-frequency-field-equations}
  \equationalias{eq:wigner-distinct-generators}
\end{equation}
Generally \(\Gop_1\ne\Gop_2\); no identification of the two local
polarization frames is assumed.

The phasors \(a_1\) and \(a_2\) are defined with a common time origin and a
prescribed inter-frequency phase convention. Under independent carrier-phase
changes \(a_j\mapsto e^{i\phi_j}a_j\),
\[
  \widehat\varrho_{12}
  \mapsto
  \exp\!\left[i(\phi_1-\phi_2)\right]\widehat\varrho_{12},
  \qquad
  \Wt_{12}
  \mapsto
  \exp\!\left[i(\phi_1-\phi_2)\right]\Wt_{12}.
\]
Accordingly, complex cross-frequency phase and the raw overlap require a
synchronized baseband or otherwise phase-referenced interpretation. For a physical
receiver, this requires coherent sampling of the two frequency channels or a calibrated
relation between their local oscillators and hardware delays. Independent or
uncalibrated channel phases introduce an unknown relative phase that must be modeled,
estimated, or removed before complex cross-frequency quantities are interpreted. The
separate powers and Hilbert--Schmidt norm are insensitive to this global phase
convention. The receiver forms the complex product of the two phase-referenced carrier amplitudes. This carrier-phase requirement is separate from
polarization-frame covariance.

The field pair defines the rank-one cross-density
\begin{equation}
  \widehat\varrho_{12}
  :=
  |a_1\rangle\langle a_2|,
  \qquad
  \widehat\varrho_{21}
  =
  \widehat\varrho_{12}^{\dagger},
  \label{eq:wigner-cross-density-operator}
  \equationalias{eq:wigner-cross-density-kernel}
\end{equation}
whose normalized matrix cross-Wigner representative, using the standard
construction \cite{Wigner1932,Fannjiang2007a,Fannjiang2007b}, is
\begin{equation}
\begin{aligned}
  \Wt_{12}(\Xv,\kv;S)
  :={}&
  {\bigl(1/(2\pi\eps)^d\bigr)}
  \int_{\mathbb R^d}
  \exp\!\left[-i\kv\cdot\mathbf Y/\eps\right]
  \\
  &\quad\times
  a_1\!\left(\Xv+{\mathbf Y/2},S\right)
  a_2\!\left(\Xv-{\mathbf Y/2},S\right)^\dagger
  \,d\mathbf Y .
\end{aligned}
  \label{eq:wigner-cross-wigner-definition}
  \equationalias{eq:wigner-physical-definition}
\end{equation}
The first matrix index belongs to the frequency-1 forward fiber and the second
to the frequency-2 fiber.
The rank-one state is the elementary building block. Because the two-sided
transport equation is linear, a finite deterministic cross-density
\[
  \widehat\varrho_{12}^{(N)}
  =
  \sum_{r=1}^{N}w_r
  |a_1^{(r)}\rangle\langle a_2^{(r)}|,
  \qquad w_r\ge0,
\]
obeys the same law term by term. This extension permits the finite weighted launch
aggregation used for Section~\ref{sec:results} diagnostics, but it does not
introduce stochastic source coherence, ensemble closure, or the rank-one product
identity used below for \(\mathcal I_{12}\). Text S6 gives the kernel and physical-coordinate
definition; the two representations satisfy
\begin{equation}
  \Wt_{12}(\Xv,\kv;S)
  =
  k_*^d
  \Wt_{12,\mathrm{phys}}
  (L_{\mathrm{med}}\Xv,k_*\kv;L_{\mathrm{med}}S).
  \label{eq:wigner-normalized-physical-relation}
\end{equation}

\subsection{Two-Sided Star Transport}
\label{sec:wigner-transport}

Differentiating the cross-density gives
\begin{equation}
\begin{gathered}
  \eps\partial_S\widehat\varrho_{12}
  =
  \widehat{\Gop}_1\widehat\varrho_{12}
  +
  \widehat\varrho_{12}\widehat{\Gop}_2^\dagger
  +
  \widehat{\mathcal R}_{12},
  \\
  \widehat{\mathcal R}_{12}
  =
  |\rho_1\rangle\langle a_2|
  +
  |a_1\rangle\langle\rho_2|,
  \qquad
  \|\widehat{\mathcal R}_{12}\|_{\mathrm{HS}}
  \le
  (C_1+C_2)\eps^2\|a_1\|_{L^2}\|a_2\|_{L^2}.
\end{gathered}
  \label{eq:wigner-density-operator-evolution}
  \equationalias{eq:wigner-density-remainder}
  \equationalias{eq:wigner-density-remainder-bound}
\end{equation}
The right action is therefore the adjoint action of the frequency-2 generator.
Define
\begin{equation}
  \operatorname{Op}^{\mathrm W}_\eps(A^{\star\dagger})
  :=
  \operatorname{Op}^{\mathrm W}_\eps(A)^\dagger .
  \label{eq:wigner-star-adjoint}
\end{equation}
For ordinary Weyl quantization, \(A^{\star\dagger}=A^\dagger\)
\cite{Zworski2012}. Weyl correspondence then yields the established two-sided
Wigner--Moyal form \cite{Moyal1949,Fannjiang2007a,Fannjiang2007b}, realized here
between two independently reduced first-order positive-flux Maxwell spaces:
\begin{equation}
  \eps\partial_S\Wt_{12}
  =
  \Gop_1\star_\eps\Wt_{12}
  +
  \Wt_{12}\star_\eps\Gop_2^{\star\dagger}
  +
  \mathcal R_{12}.
  \label{eq:wigner-two-frequency-transport}
\end{equation}
Here \(\mathcal R_{12}=O(\eps^2)\) in the scaled Wigner norm
\((2\pi\eps)^{d/2}\|\cdot\|_{L^2}\), which equals the density-operator
Hilbert--Schmidt norm, and vanishes for the exact truncated reduced
model. The full-star equation is exact for the pseudodifferential model formed
from \(\Gop_j^{[0]}+\eps\Gop_j^{[1]}\); it is not a complete second-order
Maxwell model. In the collisionless retained model,
\begin{equation}
  \eps\partial_S\Wt_{12}
  =
  \Gop_1\star_\eps\Wt_{12}
  -
  \Wt_{12}\star_\eps\Gop_2
  +
  O(\eps^2),
  \label{eq:wigner-lossless-two-sided-form}
\end{equation}
which is not a single commutator when \(\Gop_1\ne\Gop_2\).

The further first-gradient expansion below requires a phase-space state class
with a uniform Moyal remainder estimate. On such a class,
the remainder is measured in the scaled Wigner norm defined above; for general
prescribed \(L^2\) field pairs the display is a formal expansion:
\begin{equation}
\begin{aligned}
\eps\partial_S\Wt_{12}
={}&
\Gop_1\Wt_{12}
-\Wt_{12}\Gop_2
\\
&+{i\eps/2}
\left(
\Poi{\Gop_1}{\Wt_{12}}
-\Poi{\Wt_{12}}{\Gop_2}
\right)
+O(\eps^2).
\end{aligned}
\label{eq:wigner-lossless-expanded}
\end{equation}
For coherent angular components separated by a fixed momentum, interference
fringes can have derivatives of order \(\eps^{-1}\); the extra regularity
condition then fails. The full-star equation remains the field model's
operator-equivalent density law. Text S6 gives the norm identity and a scalar
countercheck of the gradient truncation. Higher Moyal terms from the retained
generator describe that model's exact density evolution; a second-order
Maxwell reduction additionally requires the second-order field generator.

\subsection{Duality, Marginals, and Equal-Frequency Reduction}
\label{sec:wigner-structure}

Adjoint duality and the momentum marginal are
\begin{equation}
  \Wt_{21}
  =
  \Wt_{12}^{\star\dagger},
  \qquad
  \mathsf C_{12}(\Xv,S)
  :=
  \int_{\mathbb R^d}\Wt_{12}(\Xv,\kv;S)\,d\kv
  =
  a_1(\Xv,S)a_2(\Xv,S)^\dagger .
  \label{eq:wigner-duality}
  \equationalias{eq:wigner-local-coherency-marginal}
\end{equation}
Thus \(\mathsf C_{21}=\mathsf C_{12}^\dagger\). This remains a reduced-field
coherency relation; antenna and receiver operations are separate.

For \(\omega_1=\omega_2=\omega\) with the same reduced field on both sides,
\begin{equation}
\begin{gathered}
  \widehat\varrho_{11}=|a_1\rangle\langle a_1|\succeq0,
  \qquad
  \Wt_{11}^{\star\dagger}=\Wt_{11},
  \\
  \eps\partial_S\Wt_{11}
  =
  \Gop_1\star_\eps\Wt_{11}
  -
  \Wt_{11}\star_\eps\Gop_1
  +
  \mathcal R_{11}.
\end{gathered}
  \label{eq:wigner-equal-frequency-structure}
  \equationalias{eq:wigner-equal-frequency-transport}
\end{equation}
Positivity belongs to the density operator and its coherency marginal, not
pointwise to the Wigner matrix.

\subsection{Independent Polarization-Frame Covariance}
\label{sec:wigner-covariance}

Let the two frequency frames change independently. Their fields and generators
obey
\begin{equation}
\begin{aligned}
  \Rop_j'&=\Rop_j\star_\eps\mathsf V_{j,\eps},
  &
  \Lop_j'
  &=\mathsf V_{j,\eps,\star}^{-1}\star_\eps\Lop_j,
  \\
  a_j'
  &=
  \operatorname{Op}^{\mathrm W}_\eps
  (\mathsf V_{j,\eps,\star}^{-1})a_j+O(\eps^2),
  &
  \Gop_j'
  &=
  \mathsf V_{j,\eps,\star}^{-1}
  \star_\eps\Gop_j\star_\eps\mathsf V_{j,\eps}
  -
  \eps\mathsf V_{j,\eps,\star}^{-1}
  \star_\eps\partial_S\mathsf V_{j,\eps}
  +O(\eps^2).
\end{aligned}
  \label{eq:wigner-independent-frame-change}
  \equationalias{eq:wigner-amplitude-frame-change}
  \equationalias{eq:wigner-generator-frame-change}
\end{equation}
The cross state transforms as
\begin{equation}
  \Wt_{12}'
  =
  \mathsf V_{1,\eps,\star}^{-1}
  \star_\eps\Wt_{12}
  \star_\eps
  \left(\mathsf V_{2,\eps,\star}^{-1}\right)^{\star\dagger}
  +
  O(\eps^2).
  \label{eq:wigner-state-frame-covariance}
\end{equation}
The independent left and right actions follow by applying the two
single-carrier coordinate changes to the cross-density. Their consistent
realization uses the reduced Maxwell generators and field reconstructions.
The derivatives of the left and right frame factors supply exactly the
inhomogeneous connection terms in the transformed generators, so
Equation~\eqref{eq:wigner-two-frequency-transport} retains its form. Text S6 gives
the complete covariance calculation. For star-unitary
changes between flux-normalized frames,
\begin{equation}
  \Wt_{12}'
  =
  \mathsf V_{1,\eps}^{\star\dagger}
  \star_\eps\Wt_{12}
  \star_\eps\mathsf V_{2,\eps}
  +
  O(\eps^2).
  \label{eq:wigner-star-unitary-state-law}
\end{equation}
This left--right transformation maps between the two independently chosen
carrier frames.

\subsection{Collisionless Powers and Rank-One Consistency}
\label{sec:wigner-invariants}

For the remainder-free collisionless model defined by Weyl quantization of
\(\Gop_j^{[0]}+\eps\Gop_j^{[1]}\), whose coefficients are individually
anti-Hermitian (Text S4),
\begin{equation}
  \partial_S\|a_j\|_{L^2}^2=0,
  \qquad
  \mathcal I_{12}
  :=
  \operatorname{Tr}
  (\widehat\varrho_{12}\widehat\varrho_{21})
  =
  \|\widehat\varrho_{12}\|_{\mathrm{HS}}^2
  =
  \|a_1\|_{L^2}^2\|a_2\|_{L^2}^2 .
  \label{eq:wigner-separate-powers}
  \equationalias{eq:wigner-cross-HS-invariant}
\end{equation}
The separate powers are the primary invariants. For the elementary rank-one state,
\(\mathcal I_{12}\) is a corollary consistency invariant equal to their product;
it is intrinsic through the retained order under independent star-unitary frame
changes but carries no additional relative-phase information. By contrast, the
coordinate-dependent raw overlap satisfies
\begin{equation}
  \mathcal Q_{12}
  :=
  \operatorname{Tr}\widehat\varrho_{12}
  =
  \langle a_2,a_1\rangle_{L^2},
  \qquad
  \eps\partial_S\mathcal Q_{12}
  =
  \operatorname{Tr}
  \!\left[
    (\widehat{\Gop}_1-\widehat{\Gop}_2)
    \widehat\varrho_{12}
  \right]
  \label{eq:wigner-raw-cross-overlap}
  \equationalias{eq:wigner-cross-overlap-balance}
\end{equation}
in the remainder-free lossless model, and is not generally conserved,
independent-frame invariant, or independent-carrier-phase invariant.

A stochastic extension would specify an ensemble or random medium and derive
the associated scattering and moment equations
\cite{Fannjiang2007a,Fannjiang2007b}.

\subsection{Dimensional formulation}
\label{sec:wigner-dimensional-handoff}

Let
\begin{equation}
  \Gop_{j,\mathrm{phys}}:=k_*\Gop_j,
  \qquad j\in\{1,2\}.
  \label{eq:wigner-physical-generators}
\end{equation}
With \(\star\) denoting the physical Weyl product on
\((\mathbf x_\perp,\mathbf k_\perp)\), the dimensional law is
\begin{equation}
  \partial_s\Wt_{12,\mathrm{phys}}
  =
  \Gop_{1,\mathrm{phys}}\star\Wt_{12,\mathrm{phys}}
  +
  \Wt_{12,\mathrm{phys}}
  \star\Gop_{2,\mathrm{phys}}^{\star\dagger}
  +
  \mathcal R_{12,\mathrm{phys}},
  \label{eq:wigner-physical-transport}
\end{equation}
with
\(\mathcal R_{12,\mathrm{phys}}=O(k_*\eps^2)\) under the same fixed-range
interpretation. Section~\ref{sec:results} tests numerical realization of the common-chart construction,
right action, the derived direct-field/Wigner representation equivalence, equal-frequency structure,
collisionless invariants, and independent-frame covariance.

\subsection{Finite-band packet and receiver error control}
\label{sec:packet-receiver-bound}

The reconstructed fields also permit a quantitative receiver-error estimate.
Isolated-cluster effective evolution and its error control are established
adiabatic results \cite{PanatiSpohnTeufel}; rigorous Maxwell dynamics and
bounded quadratic observables have been treated in modulated photonic
crystals \cite{DeNittisLein2014}. We specialize these principles to the
fixed-frequency axial-flux realization, retaining its explicit reconstruction
and two independently propagated carriers.
Later ray-optics work includes gyrotropic weights and mixed-state quadratic
observables \cite{DeNittisLein2017}; its periodic, nondispersive, isolated-band
time-evolution setting differs from the present axial cluster problem.

For a stratified medium, each physical transverse Fourier momentum is
preserved. In the common normalization of
Eq.~\eqref{eq:wigner-common-normalization}, write
$\eps\partial_SF_j=iH_j(S,\kv)F_j$. Let $T_j$ denote its propagation from
the corrected initial embedding, and $V_j$ the reconstructed first-order
propagation. Both map the two-component input space into the physical
four-field space. Text S13 proves the following statement.

\begin{proposition}[Uniform finite-band reconstruction error]
\label{prop:uniform-packet-error}
On a fixed compact range interval and transverse momentum band $K$, suppose
the balanced range matrices form a uniformly $C^2$ family with positive
range energy $\Xi H_j>0$ and uniform positive lower and upper energy bounds.
Use the canonical whole-forward-cluster frame and its first-order correction,
with matched initial physical fields. Then
\begin{equation}
 \|T_j(S)-V_j(S)\|_{L^2(K)\to L^2(K)}
 \le b_j(S)=O(\eps).
 \label{eq:packet-transfer-bound}
\end{equation}
The residual integral defining $b_j$ uses material derivatives, the external
gap and the positive margin. Its constants are uniform through internal
polarization degeneracy and independent of Fourier resolution. The band $K$
is fixed as $\eps$ decreases.
\end{proposition}

For an input cross-covariance $C_{12}$ and bounded polarized receiver
functionals $u_j$, define
$\widetilde z=\langle u_1,V_1C_{12}V_2^\dagger u_2\rangle$.
Expansion of the two receiver row maps gives the computable sufficient bound
\begin{equation}
\begin{aligned}
 |z-\widetilde z|\le B_z:={}&\|C_{12}\|\bigl(
 b_1\|u_1\|\|V_2^\dagger u_2\|
 +b_2\|u_2\|\|V_1^\dagger u_1\|\\
 &\hspace{36mm}+b_1b_2\|u_1\|\|u_2\|\bigr).
\end{aligned}
\label{eq:packet-receiver-bound}
\end{equation}
Here $z$ uses $T_j$ in place of $V_j$. If $B_z<|\widetilde z|$, the
circular phase error is at most $\arcsin(B_z/|\widetilde z|)$ and the
relative complex error is at most $B_z/(|\widetilde z|-B_z)$.
These quantities use the reduced solution and coefficient residuals.
Map norms are operator norms on the indicated Hilbert spaces.
Near a receiver null the absolute bound remains applicable while the phase
and relative estimates can become uninformative.

The proposition concerns the reduced fields and their exact cross-density,
represented by the full-star law
\eqref{eq:wigner-two-frequency-transport}. Coherent components at separated
angles can produce rapidly oscillating Wigner fringes; a finite-gradient
Moyal expansion requires the corresponding phase-space regularity.
The invariant-band hypothesis covers stratified propagation. Text S13 gives
a physical sufficient admission condition and the separate extension to
trace-class input cross-covariance operators.

\subsection{Residual receiver bound for a transversely varying finite model}
\label{sec:transverse-receiver-certificate}

For a transversely varying medium, a specified Fourier projection gives a
finite ordered-Maxwell reference and a computable reconstruction residual.
Residual-based evolution bounds are established
\cite{WirtzSorensenHaasdonk2014,JaweckiAuzingerKoch2020}, as are certified
reduced-Maxwell outputs \cite{ChenEtAl2010,HessBenner2016}. We apply that
framework to the realized MWT maps, with a stability constant obtained
directly from the dielectric bounds and retained transverse cutoff.

At either carrier let $A_V=iH_V$ be the impedance-balanced range matrix,
formed by exact longitudinal elimination followed by the specified transverse
projection. Write $k=\omega/c$, and suppose
$mI_3\le\epsilon_r\le M I_3$ and the retained momenta satisfy
$|\mathbf k_\perp|\le q<k\sqrt m$. Text S14 proves
\begin{equation}
 \alpha I\le\Xi H_V\le\beta I,\qquad
 \alpha=k\min(m,1)\left(1-{q^2/\bigl(k^2m\bigr)}\right),\qquad
 \beta=k\max(M,1).
 \label{eq:transverse-material-bound}
\end{equation}
For coefficients independent of range, energy conservation therefore gives
$\|e^{sA_V}\|_2\le\sqrt{\beta/\alpha}$ for $s\ge0$.

Let $\mathcal R$ and $\mathcal G$ be the realized first-order reconstruction
and skew-Hermitian amplitude matrices on the chosen finite spaces.
With matched initial field $F(0)=\mathcal R a_0$, set
$\widetilde F(s)=\mathcal R e^{s\mathcal G}a_0$. Then
\begin{equation}
 \|F(s)-\widetilde F(s)\|_2\le e(s):=
 \sqrt{{\beta/\alpha}}
 \int_0^s\| (\mathcal R\mathcal G-A_V\mathcal R)
                    e^{t\mathcal G}a_0\|_2\,dt.
 \label{eq:transverse-residual-bound}
\end{equation}
The reference matrix enters the residual; its propagated solution and
eigenvalues are unnecessary for this bound. For fixed laboratory receivers,
put $\widetilde v_j=u_j^\dagger\widetilde F_j$,
$d_j=\|u_j\|_2e_j$, and $\widetilde z=\widetilde v_1\widetilde v_2^*$.
The absolute cross-receiver bound is
\begin{equation}
 |z-\widetilde z|\le\eta:=d_1|\widetilde v_2|
                  +d_2|\widetilde v_1|+d_1d_2.
 \label{eq:transverse-cross-bound}
\end{equation}
If $\eta<|\widetilde z|$, the relative error is bounded by
$\eta/(|\widetilde z|-\eta)$. Text S14 gives a midpoint-panel formula
including an analytic Taylor-remainder allowance for the integral.
This calculation controls the declared finite reference. Transverse band
truncation and a continuum limit require separate estimates.
The numerical test uses the sampled Fourier realization specified in Text S14.

\section{Numerical Methods and Results}
\label{sec:results}
\label{sec:results-evidence-architecture}
\label{sec:results-definitions}

We test the complex voltage product at a phase-referenced receiver in three prescribed cold-plasma configurations at carrier ratio 1.6. We vary the field strength down to zero in a stratified plasma, propagate through a plasma varying in both transverse directions, and center a beam on a magnetic X-line. In the second test we hold the launch and reconstruction fixed and compare the principal and first-order propagation generators against
the same finite Maxwell reference. The second test spans one reference
wavelength on a periodic cell of side 16 reference wavelengths and
retains 25 scalar Fourier modes. Supplementary Material Texts S13 and S14 give
the launches, receiver projections and residual calculations.

We used OpenAI Codex with GPT-6.1 Sol to implement and test the transport algorithms and prepare Figures~\ref{fig:framework}, \ref{fig:fixed-range-convergence} and S1, and with GPT-6.2 Sol to plot the field and receiver errors in Figure~\ref{fig:receiver-summary}. We used Codex with GPT-6.2 Astra to check equations, numerical values and citations and to implement and test the field-reversal and magnetic X-line calculations in Texts S13 and S14.

\subsection{Finite-angle packet receiver test at three field strengths}
\label{sec:packet-receiver-test}

We test Proposition~\ref{prop:uniform-packet-error} with
$X_1(S)=0.24+0.04\sin S$, $Y_1=0.18\delta$ and the divergence-free prescribed
field $\mathbf B(S)=-\delta B_*(\cos S,\sin S,0)$, $B_*>0$, on
$S\in[-0.6,0.6]$.
The carrier ratio is $1.6$, with $X_j=X_1/\nu_j^2$ and
$Y_j=Y_1/\nu_j$. The same physical transverse momenta are used at both
carriers. The dielectric lower bound exceeds $0.6797$, so the entire band
$|\kv|\le0.65$ satisfies the sufficient positive-energy admission criterion
in Text S13.

The receiver test coherently superposes the two nonzero momenta
$(0.35,0.25)$ and $(0.55,0.34)$ with equal launch weights, and applies an
equal-weight first-electric-component receiver. The full-rank complex input
polarization cross-covariance, Fourier-cell convention and receiver are specified in
Text S13. Their choices precede evaluation of the output. Table~\ref{tab:packet-receiver}
reports the fixed $\eps=0.01$ test against the sufficient one-percent relative
complex-error target.

\begin{table}[htbp]
\centering\small
\caption{Coherent two-angle receiver at carrier ratio $1.6$ and
$\eps=0.01$. Bounds are evaluated residual estimates using ordinary refined
quadrature. The reference is the separately propagated four-field Maxwell
system with the same corrected initial field. Data and code: Ref.~\cite{DurgonicsZenodoMWTRevision2026} (\url{https://doi.org/10.5281/zenodo.24365670}).}
\label{tab:packet-receiver}
\begin{tabular}{rrrr}
\toprule
$\delta$ & Relative bound (\%) & Relative error (\%) & Phase bound (rad)\\
\midrule
1 & 0.3952 & 0.002021 & $3.937\times10^{-3}$\\
0.1 & 0.04175 & 0.0002848 & $4.173\times10^{-4}$\\
0 & 0.03646 & 0.0002807 & $3.645\times10^{-4}$\\
\bottomrule
\end{tabular}
\end{table}

All three evaluated bounds meet the target. At $\delta=0$ the two forward
roots coincide along the entire path, while the density gradient keeps the
first-order reconstruction nonzero. The complete campaign contains 54
carrier/parameter comparisons; adaptive range refinement reaches 4096 steps.
Its largest last-step sensitivity is $0.196\%$ of the corresponding
field-model discrepancy. Propagating that sensitivity into this receiver
gives less than $0.088\%$ of its measured complex discrepancy at
$\eps=0.01$. Text S13 gives the derivative and quadrature checks, numerical
refinement results and principal-control launch convention. The continuum proposition is analytic; these numerical
bound evaluations use floating-point norms and quadrature.

A same-launch ablation keeps $R+\eps R_1$ at launch and reconstruction
and omits only the range connection $-LR'$ from the reduced equation.
At $\eps=0.01$, ablated/retained receiver errors are $170.9$, $57.37$,
and $1.000$ for $\delta=1,0.1,0$. The zero endpoint is required because
the connection vanishes there. The comparison isolates the connection contribution in the canonical
gauge with fixed physical endpoints (Text S13). In a separate normal-incidence
field reversal, the reconstructed fields remain within their residual
bounds as the forward roots touch quadratically at the null.
The polarization axes rotate through 1.2 rad over the path, faster than
the O--X beat everywhere (beat-to-rotation ratio below 0.71).
For either launch mode, the fractions of exit forward power in the other
local mode are $86.70\%$ and $86.86\%$ at the two carriers, close to the
fixed-polarization projection $\sin^2(1.2)=86.87\%$ (Text S13.6).

\subsection{A material-based receiver decision in a two-transverse plasma}
\label{sec:transverse-receiver-results}

We next evaluate Eq.~\eqref{eq:transverse-residual-bound} for a prescribed
solenoidal cold-plasma texture varying in both transverse coordinates.
The periodic cell has side $16\lambda_{\rm ref}$; the propagation range is
$\lambda_{\rm ref}$, and the carrier ratio is $1.6$. Text S14 specifies the
density, magnetic field, source and fixed laboratory $E_x$ zero-Fourier-mode
receiver. The retained support has 25 scalar modes, giving a 100-component
ordered reference and a 50-component forward amplitude model.

\begin{figure*}[t]
  \centering
  \includegraphics[width=16.9cm]{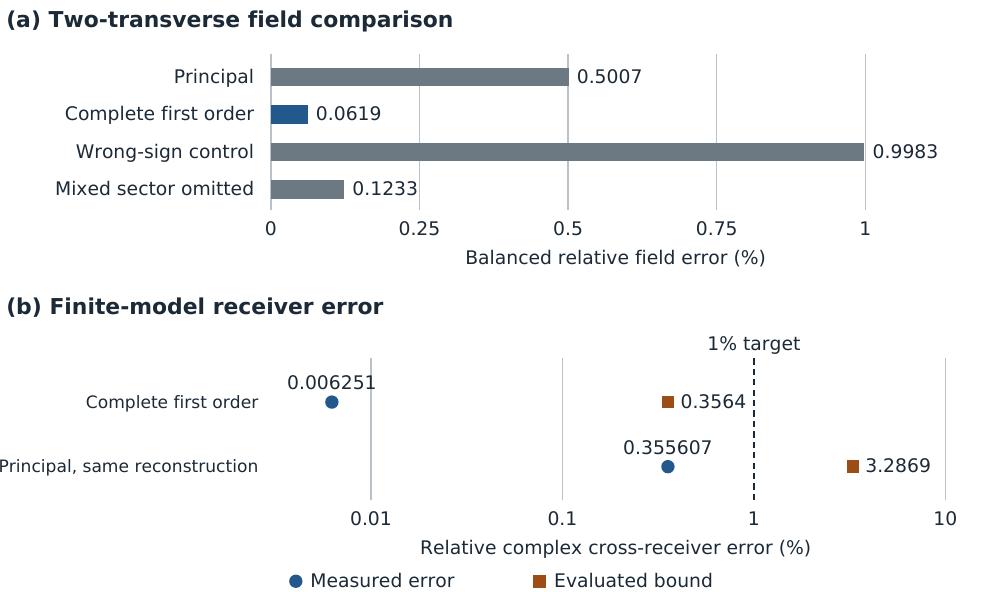}
  \caption{%
    Two-transverse field comparison and receiver-error estimates in two distinct
    benchmarks. Panel (a) shows balanced tangential-field errors at the final
    Fourier support in the synthetic Hermitian-dielectric test. All four
    generators share the same launch and first-order reconstruction; the complete
    generator reduces the principal-control error by approximately eightfold.
    In panel (b), circles give the relative error in the complex receiver product computed against the finite Maxwell reference. Squares give the upper bound evaluated from the model residuals and material constants. Both circles lie below the dashed 1\% target. The upper bound is 0.3564\% for the complete first-order model, below the target, and 3.2869\% for the principal control, above it. Bounds include an analytic integration remainder
    and use ordinary floating-point evaluation. The panels summarize two separate benchmarks with different material profiles (Tables~\ref{tab:two-transverse-resolved} and \ref{tab:transverse-receiver-decision}).
    Data and code: Ref.~\cite{DurgonicsZenodoMWTRevision2026} (\url{https://doi.org/10.5281/zenodo.24365670}).
  }
  \label{fig:receiver-summary}
\end{figure*}

The first-order model uses the complete Weyl generator and reconstruction.
A propagation control keeps that same reconstruction and physical launch,
and replaces the generator by its principal part. The field bounds use
only the analytic material constants of
Eq.~\eqref{eq:transverse-material-bound} and model residuals. The reference
propagation is evaluated separately to measure the discrepancies.
Table~\ref{tab:transverse-receiver-decision} gives the receiver decision. Figure~\ref{fig:receiver-summary}(b) compares the error and its bound for each propagation model.
\begin{table}[htbp]
\centering
\caption{Relative complex cross-receiver errors and evaluated sufficient
bounds against the specified finite ordered reference. Data and code: Ref.~\cite{DurgonicsZenodoMWTRevision2026} (\url{https://doi.org/10.5281/zenodo.24365670}).}
\label{tab:transverse-receiver-decision}
\begin{tabular}{lrr}
\toprule
Propagation & Bound (\%) & Measured error (\%)\\
\midrule
Complete first order & 0.3564 & 0.006251\\
Principal, same reconstruction & 3.2869 & 0.355607\\
\bottomrule
\end{tabular}
\end{table}
\FloatBarrier

Direct comparison with the finite Maxwell reference gives a receiver error of 0.006251\% for the complete first-order model and 0.355607\% for the principal control. Both meet the 1\% target in this test. Of the two residual bounds, only the complete model's, 0.3564\%, lies below 1\%, so the bound establishes that accuracy for the complete model alone. Increasing coefficient quadrature from
$12\times12$ to $16\times16$ changes the saved fields by at most
$2.3\times10^{-12}$ at fixed support. These results concern one short-range
finite model. The evaluated bounds include the analytic integration remainder
and use ordinary floating-point matrix operations.
For a beam centred on a transverse magnetic X-line, the ordinary polarization
line has direction-dependent limits at the null, while the forward-pair
reconstruction gives a $0.51625\%$ receiver-error bound and a measured
error of $0.006679\%$ on 81 Fourier modes (Text S14.5).

\FloatBarrier

\subsection{Degeneracy conditioning and an exact dual-carrier reference}
\label{sec:global-frame-benchmark}

The global construction permits a direct comparison between whole-cluster
regularity and individual modal conditioning. At normal incidence with
$X=0.24$, vary the magnetic direction through a transverse orientation and
decrease $Y$. At the transverse point, the internal gap is $O(Y^2)$,
individual eigenline-projector derivatives are $O(|Y|^{-1})$, and the
canonical whole-cluster frame derivative is $O(|Y|)$. Text S12 derives the
exact formulas and verifies the conditioning bound. At $Y=0.00375$, the
internal and external gaps are $2.55\times10^{-6}$ and $1.74$, the positive
margin is $0.991$, and the eigenline and canonical-frame derivative norms
are $289.3$ and $4.21\times10^{-4}$. The fixed whole-cluster frame also passes
directly through the exactly degenerate $Y=0$ limit.

For propagation, use the divergence-free prescribed background
$\mathbf B(S)=-B_*(\cos S,\sin S,0)$ with $B_*>0$, constant density and zero transverse
momentum. The tensor axis is $\mathbf b_3=(\cos S,\sin S,0)$; hence the
electron convention $\Omega_e=-eB_\parallel/m_e$ gives positive signed
$Y=\Omega_e/\omega$ for this physical field. A rotation makes both the exact four-field Maxwell problem and the
reconstructed first-order two-field problem constant-matrix equations.
Their exponentials supply an exact reference without range discretization.
Magnetoionic coupling and rotating-field reductions have established
antecedents \cite{Cohen1960,Berreman1972}; the purpose here is quantitative
verification of the present reconstruction and coherence interface.

Let $E_j$ bound the Euclidean reconstructed-field error at carrier $j$.
The physical rank-one cross-density obeys the computable bound
\begin{equation}
 \|F_1F_2^\dagger-\widetilde F_1\widetilde F_2^\dagger\|_F
 \le E_1\|\widetilde F_2\|+E_2\|\widetilde F_1\|+E_1E_2.
 \label{eq:coherence-defect-bound}
\end{equation}
The $E_j$ follow from an analytic residual and logarithmic-norm estimate
\cite{Soderlind2006}, using $M=\Xi(2P-I_4)$; Text S12 supplies the closed
formula. The reconstructed solution and prescribed coefficients suffice to evaluate the estimate before propagating the Maxwell reference field.

For frequency ratio $1.2$, common $\varepsilon=0.01$, first-carrier
$(X,Y)=(0.24,0.18)$ and $S\in[-0.6,0.6]$, the relative errors in the balanced
tangential-field norm are $3.65\times10^{-7}$ and $9.40\times10^{-8}$.
The relative cross-density error is $3.74\times10^{-7}$, below the evaluated
analytic bound $6.84\times10^{-5}$. The two endpoint other-mode power fractions are
$0.826$ and $0.858$, consistent with substantial coupling inside the retained
cluster. They are local endpoint projections. This range-only benchmark verifies the reconstructed-field calculation
and residual estimate against the full finite-dimensional Maxwell reference
using ordinary floating-point matrix evaluations.

\subsection{Known-Limit and Local Structural Verification}
\label{sec:results-structural}

The mode classification is insensitive to the ordering and phase of the eigensolver output (agreement to \(1.60\times10^{-15}\)). Sorting solely by the real eigenvalue instead gives an order-unity error. Section~\ref{sec:maxwell} gives the homogeneous dispersion check.

\begin{figure}[htbp]
  \centering
  \includegraphics[width=16.9cm]{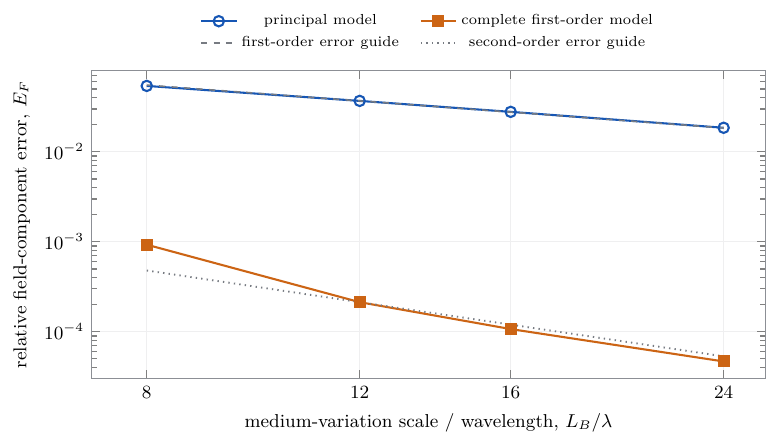}
  \caption{Fixed-physical-range convergence against the ordered four-component Maxwell
  reference. \(L_B\) is the medium-variation scale, \(\lambda\) is the carrier wavelength
  used for the convergence sequence, and \(E_F\) is the relative field-component error in fixed SI units (Text S8).
  The reported orders \(0.99\) and \(2.18\) are least-squares log--log fits
  over \(L_B/\lambda=12,16,24\); the point at \(L_B/\lambda=8\) is displayed
  but excluded from the fits. Guide lines illustrate first- and second-order scaling.
  Numerical values are given in Supplementary Table S7. Data and code: Ref.~\cite{DurgonicsBeeckZenodoMWT2026} (\url{https://doi.org/10.5281/zenodo.21804119}).}
  \label{fig:fixed-range-convergence}
\end{figure}

At fixed physical range the complete model converges approximately quadratically and the principal model approximately linearly (Figure~\ref{fig:fixed-range-convergence}). The terminal local error order for the complete model is \(2.04\). At a medium-variation scale of eight wavelengths, the field-component
error decreases from \(5.40\times10^{-2}\) for the principal model to
\(9.28\times10^{-4}\) for the complete model. This diagnostic uses the unweighted
Euclidean norm of the numerical electric and magnetic field components in fixed SI
units (Supplementary Material Text S8). The impedance-balanced comparisons in the preceding receiver tests scale the magnetic field by the reference impedance.
At fixed physical range, the normalized range shrinks as the medium scale increases. The fixed-normalized-range
estimate of Proposition~\ref{prop:uniform-packet-error} instead gives $O(\eps)$
propagated error.

In the nonseparable calculation, the complete generator improves reduced-amplitude and
reconstructed-field errors by factors \(9.0\) and \(34.1\). The Blanes--Moan
commutator-free propagator \cite{BlanesMoan2006} documented in Supplementary Material
Text S7.3 has an observed refinement order of \(4.23\) for the nominally
fourth-order method.

An independent calculation recovers the complete two-transverse coefficient to a relative error of \(5.35\times10^{-9}\). Restriction to one transverse coordinate recovers the corresponding coefficient exactly. Text S8.5 gives the flux, phase-space and frame-covariance residuals for the identities in Sections~\ref{sec:projector}--\ref{sec:2d}.

\subsection{Two-Transverse Propagation on Coarse Grids}
\label{sec:results-two-dimensional}

The periodic two-transverse calculation used $N=8$ and $N=10$
grids with band-limited launches targeting the mixed sector and the
remaining $X_2$-derivative sector. Its mixed-launch complete-model error
increased from $5.88\times10^{-3}$ to $2.14\times10^{-2}$ under refinement;
its largest complete-model flux drift increased from $4.59\times10^{-5}$
to $9.97\times10^{-4}$. The coarse-grid tests showed sensitivity to the omitted terms, while
absolute accuracy remained unresolved. Supplementary Table S8 gives the errors for each grid and launch. The independent Fourier--Galerkin calculation below refines spatial quadrature and momentum support separately.

\subsection{A numerically resolved two-transverse reference-model comparison}
\label{sec:two-transverse-resolved}
The two-transverse test uses an independent spatial Fourier--Galerkin realization.  Its Weyl matrix uses
the actual midpoint momentum,
$[\operatorname{Op}^{\rm W}(a)]_{pq}=\widehat a_{p-q}((k_p+k_q)/2)$,
without periodically identifying momentum.  An independently assembled
ordered-Maxwell operator supplies the four-component reference in the
same retained Fourier space. The periodic, nonseparable Hermitian dielectric
texture uses the algebraic cold-plasma tensor with synthetic orientation
parameters. Those parameters do not define a divergence-free magnetic field;
this calculation tests the ordered operator and its reduction. Its stress
amplitude three, oblique carrier, and one-wavelength range
are specified in the supplementary benchmark method.

The primary error uses the impedance-balanced tangential-field state
$(E_x,E_y,\eta_0H_x,\eta_0H_y)^T$ without fitting an exit-field phase or
amplitude.  All generator-sensitivity controls share the complete
first-order launch and reconstruction map.  Here $G_1$ denotes the dimensional first-order correction, including its
scale factor, and $G_0$ the dimensional principal generator. At the largest tested square
support, $M=8$ in each transverse direction, Table~\ref{tab:two-transverse-resolved}
reports the measured errors.
\begin{table}[htbp]
\caption{Two-transverse generator comparison at the final retained support.
All models use the same first-order launch and tangential-field reconstruction. Data and code: Ref.~\cite{DurgonicsZenodoMWTRevision2026} (\url{https://doi.org/10.5281/zenodo.24365670}).}
\label{tab:two-transverse-resolved}
\centering
\begin{tabular}{lr}
\hline
Propagated generator & Balanced relative tangential-field error\\
\hline
$G_0$ & $5.01\times10^{-3}$\\
$G_0+G_1$ & $6.19\times10^{-4}$\\
$G_0-G_1$ & $9.98\times10^{-3}$\\
$G_0+G_1$ with mixed-$D_1$ sector omitted & $1.23\times10^{-3}$\\
\hline
\end{tabular}
\end{table}
The complete generator improves the principal-generator control by a
factor of approximately $8.1$ in this case.  The mixed-sector omission
approximately doubles the error.  The launch and reconstruction are held fixed throughout these
generator-sensitivity comparisons.

The final retained-band refinement, $M=7\to8$, changes the reference and
complete-model fields by $8.25\times10^{-6}$ and $8.24\times10^{-6}$,
respectively.  It changes their error vector by $4.34\times10^{-7}$,
or $0.070\%$ of the complete-model error. The individual reference-field
step is $1.33\%$ of that model error. Spatial refinement at this final
support from $N=36$ to $40$ changes the reference and complete fields by
$1.07\times10^{-14}$ and $1.49\times10^{-14}$, respectively. Halving the
local derivative step from $0.001$ to $0.0005$, tested at $M=5$, changes the complete field by
$2.30\times10^{-10}$. The support-refinement difference sets the measured
field precision; the supplementary error budget records the numerical criteria.
Homogeneous propagation closes near $10^{-14}$, and the local mixed-symbol
contribution to $D_1$ and $G_1$ vanishes at roundoff when transverse momentum is parallel to
$\nabla_\perp\epsilon_{zz}^{-1}$.  These results establish a resolved
two-transverse mixed-sector effect for this periodic, static benchmark.

\subsection{L-band application and numerical controls}
\label{sec:results-two-frequency}
\label{sec:results-development-holdout}
\label{sec:results-realistic}

The six L-band cases test sensitivity to the propagation generator at
specified carrier frequencies. Dev, A1 and A2 are short-range
stress tests; Rdev, B1 and B2 use terrestrial parameter scales over
1,000, 1,800 and 425 km, respectively. Their prescribed dielectric
textures generally violate the magnetic divergence constraint when
interpreted as magnetic fields. Table~\ref{tab:results-cases} summarizes
the outcome of each test. Text S8 gives the parameters, grid checks
and prespecified criteria. For GPS L1/L2, independent Wigner and field
integrations on the common physical grid agree to
$2.54\times10^{-13}$ (Supplementary Material Table S9).

\begin{table}
\caption{Numerical cases, roles, and outcomes. Detailed configurations
are given in Supplementary Material Text S8.2. Data and code: Ref.~\cite{DurgonicsBeeckZenodoMWT2026} (\url{https://doi.org/10.5281/zenodo.21804119}).}
\label{tab:results-cases}
\centering
\scriptsize\setlength{\tabcolsep}{3pt}
\begin{tabular}{p{0.07\linewidth}p{0.20\linewidth}p{0.17\linewidth}p{0.24\linewidth}p{0.23\linewidth}}
\toprule
Case & Frequencies & Regime & Purpose & Outcome \\
\midrule
Dev & \(1575.42/1227.60\) MHz & Stress development &
Ordered-Maxwell accuracy and controls & Aggregate improved; beam-group error 4.0\% higher \\
A1 & \(1575.42/1176.45\) MHz & Fixed accuracy case &
Accuracy and covariance & Accuracy comparison unresolved; covariance verified \\
A2 & \(1575.42/1207.14\) MHz & Fixed accuracy case &
Accuracy and covariance & Accuracy comparison unresolved; covariance verified \\
Rdev & \(1575.42/1227.60\) MHz & Local-Cartesian &
Stability envelope & Empirical two-level envelope; unresolved \\
B1 & \(1227.60/1176.45\) MHz & Fixed effect-size case &
Local-Cartesian effect & Resolved relative to discretization floor; below effect-size thresholds \\
B2 & \(1575.42/1176.45\) MHz & Fixed effect-size case &
Local-Cartesian effect & Phase comparison unresolved \\
\bottomrule
\end{tabular}
\end{table}

\begin{table}[!ht]
\caption{Development-case ordered-Maxwell discrepancy by diagnostic group. Ratios greater
than one in the final column favor the complete first-order model. The coherency group is
the root-mean-square of direct relative errors in the four integrated electric coherency
blocks. Data and code: Ref.~\cite{DurgonicsBeeckZenodoMWT2026} (\url{https://doi.org/10.5281/zenodo.21804119}).}
\label{tab:development-groups}
\centering
\small
\begin{tabular}{lrrrr}
\toprule
Group & Principal & Complete & Wrong sign & Principal/complete \\
\midrule
Field, carrier 1 & \(1.2346\times10^{-3}\) &
\(9.4260\times10^{-4}\) & \(2.1681\times10^{-3}\) & \(1.31\) \\
Field, carrier 2 & \(2.6094\times10^{-3}\) &
\(1.1341\times10^{-3}\) & \(5.0340\times10^{-3}\) & \(2.30\) \\
Beam & \(4.0060\times10^{-4}\) &
\(4.1670\times10^{-4}\) & \(4.0323\times10^{-4}\) & \(0.96\) \\
Coherency & \(1.1639\times10^{-3}\) &
\(9.9231\times10^{-6}\) & \(2.3251\times10^{-3}\) & \(117.3\) \\
Canonical/receiver & \(1.3571\times10^{-3}\) &
\(2.5362\times10^{-4}\) & \(6.2744\times10^{-4}\) & \(5.35\) \\
\bottomrule
\end{tabular}
\end{table}

In Dev the complete generator reduces the integrated coherency error
by a factor of 117 while increasing the beam error by about 4\%
(Table~\ref{tab:development-groups}). A1 and A2 pass the covariance
checks but leave the accuracy ranking unresolved. Rdev's empirical
two-grid envelope stays below the screening thresholds despite its
failed stability check. B1 resolves a model difference above the
estimated discretization floor and below every prespecified effect-size
threshold. B2's receiver-phase comparison remains unresolved under
refinement. These thresholds describe the numerical screening experiment;
detectability would also require a receiver sensitivity estimate
(Supplementary Material Tables S10--S13).

\FloatBarrier

\section{Discussion}
\label{sec:discussion}

\subsection{Propagation State and Physical Interpretation}
\label{sec:discussion-position}

The reduction retains a two-component forward field whose reconstruction
and axial-flux normalization are tied to the ordered Maxwell system. Its
first-order generator combines the ordered-to-Weyl correction, projector
and frame corrections, Poisson terms, and range connection
(Eq.~\eqref{eq:g1-six-term}). This explicit combination lets the same
approximation be used for field propagation and for two-frequency coherence.
The independently framed state in
Eq.~\eqref{eq:wigner-two-frequency-transport} completes that passage: its
two indices belong to the forward spaces at the respective carriers, and
therefore transform by independent left and right frame actions. Physical
field reconstructions and consistently transformed observables retain their
meaning under those actions.

Treating the whole forward cluster is useful near internal modal
degeneracy. The projector remains defined as the ordinary and extraordinary
eigenvalues approach each other, provided the cluster stays separated from
the excluded spectrum and has positive axial flux. The global frame
and structured Sylvester bound in Section~\ref{sec:global-positive-frame}
make its conditioning explicit through the external gap and positive margin.

The mixed coefficient in Eq.~\eqref{eq:2d-mixed-cross-product} is
proportional to
\[
(\nabla_{X_\perp}a\times\boldsymbol{\kappa})_s
= (\partial_1a)\kappa_2-(\partial_2a)\kappa_1,
\qquad a=\varepsilon_{ss}^{-1}.
\]
It records the joint dependence on material gradients and the sampled
wavevector after longitudinal elimination. An additive lift of independent
one-transverse formulas omits this coefficient. Comparison with the electric-field formulation requires the amplitude and reconstruction maps of Sections~\ref{sec:comparison-full-transverse-parent}--\ref{sec:finite-magnetized-comparison}. The common-carrier quasioptical truncation uses its own ray chart and ordering.
Larger occupied transverse
wavevectors or stronger smooth gradients can increase the coefficient, subject
to longitudinal regularity, propagating support, and external spectral
isolation. These conditions must continue to hold when exploring lower
frequencies or stronger refraction.

The common chart gives both carrier generators the same physical position
and conjugate wavevector. Frequency-dependent ray-centered charts would
require canonical pullbacks before forming their cross state. A separate
condition concerns the phase reference: a carrier-phase change multiplies
the state by \(\exp\!\left[i(\phi_1-\phi_2)\right]\). Its complex phase therefore presupposes
a common time origin and synchronized demodulation or calibrated relative
oscillator and hardware phase. This phase convention and the choice of
polarization frames are independent parts of the construction.

\subsection{Numerical accuracy and scope}
\label{sec:discussion-evidence}

The comparisons verify the approximation and its implementation through
known limits, structural identities, independent computational routes, and
an ordered four-component Maxwell reference
\cite{Oberkampf2004,ASMEVVUQ2022,Dudson2016}. The fixed-physical-range
sequence gives the most direct evidence for the retained order: the
principal-model error scales approximately linearly with the asymptotic
parameter, while the complete-model error scales approximately quadratically.
Field--Wigner agreement and independent-frame covariance additionally test
the consistency of the two-frequency construction.

The Fourier--Galerkin comparison in
Section~\ref{sec:two-transverse-resolved} resolves generator sensitivity
in a nonseparable synthetic Hermitian dielectric. Spatial quadrature and retained momentum support are refined separately. The measured support-refinement
difference is 1.33\% of the complete-model error, and the error-vector
refinement is 0.070\%. Within that precision, the complete generator
improves on the principal control and the mixed-sector omission increases
the discrepancy.

The global-frame and rotating-field calculations add complementary evidence.
Individual eigenline conditioning can deteriorate as the internal ordinary/extraordinary (O/X) gap
closes while the whole-cluster frame remains regular. In the divergence-free
rotating-field example, an exact four-field reference tests the reconstructed
dual-carrier output and its analytic residual bound, including substantial
internal mode redistribution. For stratified media, the invariant compact
Fourier band supplies a continuum packet stability argument
(Proposition~\ref{prop:uniform-packet-error}). The fixed two-angle receiver
in Section~\ref{sec:packet-receiver-test} meets its sufficient one-percent
relative-error target at all three field strengths. In the zero-field case
the pair is degenerate throughout and the density varies with range. These bounds give a quantitative reliability
domain for the explicit reconstruction and receiver interface, using
effective-dynamics and residual-estimation principles
\cite{PanatiSpohnTeufel,DeNittisLein2014,Soderlind2006}. The fixed projected example
in Section~\ref{sec:transverse-receiver-results} admits an explicit
material-based residual calculation: the complete first-order model meets
the sufficient one-percent receiver budget, while its same-reconstruction
principal control has an inconclusive bound. Both measured errors are below
one percent. The reference operator enters this calculation, and its
propagated fields supply an independent discrepancy check. Figure~\ref{fig:receiver-summary} compares the field and receiver errors in the two transverse benchmarks.

Development-case gains vary across observables.
Table~\ref{tab:development-groups} shows improvements in both carrier fields,
the canonical/receiver group, and especially integrated electric coherency,
alongside a slightly worse beam group. The approximately 117-fold coherency
improvement is a direct Maxwell comparison. Component-level analysis would
be needed to identify its mechanism. The original accuracy comparisons and terrestrial-scale screening
results are reported in Text S8.

\subsection{Applicability and Observational Requirements}
\label{sec:discussion-limitations}

The terrestrial-scale calculations quantify first-order model sensitivity;
establishing observational significance requires higher-order uncertainty
estimates and measurement validation. Their numerical floors describe
discretization within the retained models. The transverse receiver bound
applies to the specified finite reference; extending it to the continuum
requires a truncation estimate controlling momentum coupling and the
evanescent spectrum. The transverse finite-model bound evaluations include analytic integration
remainders; the stratified calculations use refined range quadrature. Both
procedures use floating-point arithmetic without interval validation. The invariant-band stratified estimate has the
continuum scope stated in Proposition~\ref{prop:uniform-packet-error}.

The derivation applies locally in a smooth Cartesian range chart under the
constitutive and spectral conditions of
Section~\ref{sec:assumptions}. Reflection and backward coupling require a
bidirectional treatment; curved geometries require additional coordinate and
field transformations. In the fixed Cartesian retained region, maximal
positive type guarantees a global whole-cluster frame. Generalized metaplectic
geometrical optics supplies a related route through reflection points by
changing phase-space representation, including coupled vector modes and
Wigner-matrix remapping \cite{DodinEtAl2026MGO}. Connecting the present
axial-flux construction to that framework would require explicit chart and
field maps. Dissipation changes the
reduction itself. In the collisionless model,
\(G_j^{\star\dagger}=-G_j+O(\varepsilon^2)\) underlies the star-unitary
frames and balance laws. A collisional extension requires a biorthogonal
left/right construction and a new derivation of the two-frequency balances.
Application at other frequencies requires the corresponding constitutive,
spectral and numerical checks.

The elementary propagated state is the cross-density of a prescribed field
pair; finite weighted sums obey the same linear two-sided law term by term.
A statistical model can build on this deterministic kernel by specifying a
source or medium ensemble and deriving the corresponding closure.
Because the longitudinal elimination and reduced generator depend nonlinearly on the material data, their ensemble means generally depend on more than the mean material profile. The ensemble-averaged two-sided law also retains correlations between the medium and the field.
Random-fluctuation amplitude, correlation lengths and kinetic propagation
scales require assumptions beyond the fixed-range smooth-background model.
Established
ionospheric mutual-coherence and fluctuating-channel theories provide limits
against which such an extension should be tested
\cite{Knepp1983a,WagenYeh1989,GhermZernovStrangeways2005,RinoEtAl2018}.

For GNSS propagation studies, the reconstructed fields and two-frequency
coherence provide inputs to receiver sampling and polarization analyses.
Geometry-specific source and receiver operators connect them to a physical
link; receiver and estimation models then connect the fields to navigation
errors. Scintillation simulations compared with GNSS radio-occultation
measurements illustrate the statistical modeling task \cite{LudwigBarbosaEtAl2020}.
Spacecraft links through the solar wind and corona offer another application
\cite{MoleraCalvesEtAl2014,StockerEtAl2018}, subject to constitutive and
spectral checks and an accumulated-error estimate for the propagation path.

Ground GNSS, ionosonde and satellite measurements have been combined to characterize the Arctic plasma during a geomagnetic storm \cite{DurgonicsEtAl2017Arctic}. Such measurements can constrain the prescribed background for a propagation experiment.
Observational validation of the receiver prediction would require complex vector samples at both
carriers with a stable or measured relative phase. A synchronized
dual-frequency, dual-polarization receiver or calibrated vector channel
sounder could supply these data if differential hardware delay,
polarization leakage, and channel calibration were characterized.

\section{Conclusions}
\label{sec:conclusions}

We derived an explicit first-order, axial-flux-normalized Maxwell reduction
with field reconstruction and independently framed two-frequency coherence.
The retained forward cluster remains well-defined at internal polarization
degeneracy under external isolation and positive type. Electric-field
comparisons identify the representation and reconstruction shared with
established vector-wave theory.

On the fixed-physical-range sequence, fits at three medium-variation
scales gave field-component error orders of 0.99 and 2.18 for the
principal and complete generators (Figure~\ref{fig:fixed-range-convergence}).
In a separate nonseparable synthetic dielectric, the complete generator
reduced the balanced tangential-field error by a factor of 8.1 relative
to its principal part. Omitting only the mixed transverse contribution
roughly doubled that error at the same launch and reconstruction.
Independent field and Wigner integrations of the GPS L1/L2 state agreed
to $2.54\times10^{-13}$ on a common physical grid (Supplementary Material Table S9).
Divergence-free stratified plasma examples provide an exact
dual-carrier reference and a finite-band packet/receiver error bound. At
carrier ratio $1.6$, a fixed two-angle test meets a one-percent relative-error
target, including exact internal degeneracy, with evaluated bounds below $0.4\%$.
Over one reference wavelength with 25 Fourier modes, both generators reproduced the voltage product within 1\% of the finite Maxwell reference. The complete generator reduced the measured error by a factor of 57. Its residual bound was 0.36\%, compared with 3.3\% for the principal control (Table~\ref{tab:transverse-receiver-decision}). For a beam centered on a magnetic X-line, the ordinary polarization line has direction-dependent limits at the null. On 81 Fourier modes the forward-pair model gave a 0.52\% receiver-error bound and a measured error of 0.0067\% (Supplementary Material Text S14.5). A continuum
estimate would also have to control coupling to omitted transverse
momenta, including evanescent components. In the independent L-band
accuracy tests the relative ranking remained unresolved
(Table~\ref{tab:results-cases}).

The propagation operator depends on the prescribed plasma and carrier
frequencies; the antenna enters through the projection of the reconstructed
fields. Testing a spacecraft link requires density and magnetic-field profiles along the path and calibrated polarization channels with a known relative carrier phase. Over a long path, attenuation can accumulate even when the collision rate is small compared with the carrier angular frequency. Thermal corrections depend on the wavevector and on
detuning from particle resonances \cite{Stix1992}. The cold-model error
estimate integrates the reconstruction residual over the modeled range;
its coefficients depend on material derivatives, separation from excluded
modes and the positive axial-flux margin. Errors in prescribing the
dielectric response require a separate physical assessment.

\section*{Supplementary Material}
Texts S1--S12 give the assumptions, notation, derivations, numerical protocols and convergence checks.
Text S13 gives the stratified-packet receiver bound and compares reconstructed fields with Maxwell propagation for a transverse magnetic-field reversal.
Text S14 derives the finite transverse receiver bound and evaluates it for a plasma with an axial guide field and for a beam centred on a magnetic X-line.

\section*{Acknowledgments}
This work received no specific grant from any funding agency in the public,
commercial, or not-for-profit sectors. The research was conducted as part of
the authors' scholarly activities while affiliated with the Department of Space
Research and Space Technology at the Technical University of Denmark.

\section*{Author Declarations}
\subsection*{Conflict of Interest}
The authors have no conflicts to disclose.

\subsection*{Ethics Approval}
Ethics approval was not required for this theoretical and computational plasma study.

\subsection*{Author Contributions}
\textbf{Tibor Durgonics:} Conceptualization, Methodology, Software,
Validation, Formal analysis, Investigation, Resources, Data curation,
Writing -- original draft, Writing -- review and editing, Visualization,
Supervision, Project administration.
\textbf{Sarah Schultz Beeck:} Conceptualization, Methodology, Validation,
Formal analysis, Investigation, Resources, Writing -- original draft,
Writing -- review and editing, Visualization.

\section*{Data Availability}
The software, configurations and numerical results for the six-case
campaign are archived on Zenodo as version 1.0.0 \cite{DurgonicsBeeckZenodoMWT2026},
DOI: \href{https://doi.org/10.5281/zenodo.21804119}{10.5281/zenodo.21804119}.
The software and evidence package \cite{DurgonicsZenodoMWTRevision2026},
version 1.1.13, includes selected original-campaign records and the
correspondence checks, Fourier--Galerkin convergence calculations, finite-band
packet calculations and transverse residual/receiver tests, with source code,
configurations, field coefficients and checksums.
DOI: \href{https://doi.org/10.5281/zenodo.24365670}{10.5281/zenodo.24365670}.

Version 1.1.14 \cite{DurgonicsBeeckReversal2026} supplies the signed-field reversal code, endpoint modal powers and independent Maxwell comparison for Text S13.6,
DOI: \href{https://doi.org/10.5281/zenodo.24875123}{10.5281/zenodo.24875123}.
Version 1.1.15 \cite{DurgonicsBeeckNull2026} supplies the X-line projector diagnostics and fixed-spectrum receiver calculations for Text S14.5,
DOI: \href{https://doi.org/10.5281/zenodo.24876388}{10.5281/zenodo.24876388}.

\bibliography{references}
\end{document}